\documentclass[pdflatex,sn-basic]{sn-jnl}

\usepackage{graphicx} 
\usepackage{multirow}%
\usepackage{amsmath,amssymb,amsfonts}%
\usepackage{amsthm}%
\usepackage{mathrsfs}%
\usepackage[title]{appendix}%
\usepackage{xcolor}%
\usepackage{textcomp}%
\usepackage{manyfoot}%
\usepackage{booktabs}%
\usepackage{longtable}
\usepackage{algorithm}%
\usepackage{algorithmicx}%
\usepackage{algpseudocode}%
\usepackage{listings}%
\usepackage{caption}
\usepackage{booktabs}
\usepackage{float}
\usepackage{placeins}
\usepackage{rotating}

\theoremstyle{thmstyleone}%
\theoremstyle{thmstyletwo}%

\theoremstyle{thmstylethree}%
\definecolor{sectionbg}{gray}{0.90}
\definecolor{yesgreen}{rgb}{0.23, 0.43, 0.07}
\definecolor{nored}{rgb}{0.64, 0.18, 0.18}

\begin{document}

\title[Article Title]{The central region of classical bulges of S0 galaxies }

\title{The central region of classical bulges of S0 galaxies 
}


\author*[1]{\fnm{Mahendra } \sur{Verma}}\email{mahendverma@gmail.com}

\author[2]{\fnm{Laxmikant } \sur{ Chaware}}\email{chaware.laxmikant@gmail.com}

\author[3]{\fnm{S. K.} \sur{Pandey}}\email{proskp@gmail.com}


\affil*[1]{\orgaddress{Mats University, MSE\&IT, Gullu,Aarang, Raipur 493441,Chhattisgarh, India}}

\affil[2]{\orgaddress{Center for Basic Sciences, Pt. Ravishankar Shukla University, Raipur 492010, Chhattisgarh, India}}

\affil[3]{\orgaddress{ School of Studies in Physics and Astrophysics, Pt. Ravishankar Shukla University, Raipur 492010, Chhattisgarh, India}}



\abstract{We present a morphological study of the central few arcseconds of 102 lenticular (S0) galaxies, 
whose bulges are classified as classical. 
This study utilizes optical and near-infrared images 
 from the Hubble Space Telescope (HST).
 HST high-resolution imaging allows us to classify our sample into two groups: a featureless population ($\sim$25\%) and a featured population ($\sim$75\%) that exhibits central structures such as dust lanes, nuclear discs, nuclear rings, and nuclear spiral arms. We examined these galaxies across different environments (galaxy group/cluster versus field), global bar presence (barred versus unbarred hosts), and K-band luminosity dependence. Using the Wilson-Newcombe hybrid score method, we found no statistically significant differences in featured and featureless fractions across any of these comparisons. These results are consistent with a scenario in which both stochastic and internal secular processes may contribute to the observed diversity of central morphological structures.
 

  We performed bulge-disc decomposition on classical bulges using HST WFPC2/PC images and applied the Kormendy relation (KR). Based on their photometric parameters (n$<$2, and location below the 3$\sigma$ line), we identified 18 photometric composite-bulge candidates, indicating pseudobulge-like central components embedded within galaxies that are globally classified as classical bulges. In all 18 cases, HST images show that seven are globally barred. Of these seven, four exhibit a nuclear ring, and one shows a dusty spiral structure in its central region. The remaining bulges in the KR diagram (i.e., those that do not meet the photometric composite-bulge candidates criteria) are classified as pure classical bulges. Among these, 11 are globally barred, and all have nuclear bars at their centers. These photometric composite-bulge candidates suggest that pseudobulge-like structures can form in the central regions of galaxies hosting classical bulges, highlights the complex formation histories of S0 bulges. Given our fixed angular window and limited sample size, future work using a fixed physical aperture, a larger parent sample, and kinematic data will further strengthen these results.}

\keywords{Galaxies: Structure--Galaxies: Evolution--Galaxies: Lenticular--Galaxies: Bulges--Galaxies: Photometry--Galaxies: Formation}


\maketitle

\section{Introduction}\label{sec1}

\label{introduction}
The morphology of galaxies serves as a crucial tool for understanding their formation and evolutionary pathways. Lenticular (S0) galaxies, characterized by a prominent bulge and disc but lacking spiral arms, occupy a unique position in the Hubble sequence, bridging the gap between elliptical and spiral galaxies \citep{1936rene.book.....H}. This intermediate nature suggests that S0 galaxies may have experienced diverse formation scenarios, making them valuable laboratories for studying galaxy evolution.
	
	The formation and evolution of S0 galaxies have been the subject of extensive research, yet a definitive consensus remains elusive. The prevailing view suggests that S0 galaxies likely formed the majority of their stars early in the universe's history and have since undergone relatively passive evolution \citep{1980ApJ...236..351D,1998ApJ...497..188C}. Alternatively, S0 galaxies may result from the morphological transformation of spiral galaxies due to environmental effects or internal secular processes \citep{1998ApJ...502L.133B,2007ApJ...671.1503M,2011MNRAS.414..642C}. However, the specific mechanisms responsible for their formation and the factors influencing their morphological diversity are still debated.


 Studies by \citet{2007ApJ...661L..37B, 2009MNRAS.394.1991B} proposed that the formation history of S0 galaxies can follow two distinct paths, which are primarily dependent on their luminosity and environment.
 
 According to this view, more luminous S0 galaxies likely formed stars during an early epoch through hierarchical clustering. This process involves a series of minor mergers or rapid collapses followed by star formation, similar to what is observed in elliptical galaxies \citep{2005A&A...434..109A}. In contrast, less luminous S0 galaxies may have evolved from spiral galaxies whose star formation ceased due to environmental interactions such as ram-pressure stripping or galaxy harassment in dense clusters. The progenitor spirals may have developed their bulges through secular processes such as the induction of gas inflows and intense star formation induced by bars \citep{2006A&A...458..101A, 2006MNRAS.373.1125B,2007A&A...470..173B}. However, in both scenarios, S0 galaxies tend to host prominent bulges. 
 A crucial aspect of comprehending the formation and evolution of S0 galaxies is the investigation of their bulges.    Bulges are traditionally classified into two main types: classical bulges and pseudobulges. Classical bulges are spheroidal components thought to form through violent processes such as mergers or rapid collapse, leading to a bulge with properties similar to those of elliptical galaxies \citep{2004ARA&A..42..603K,2005MNRAS.358.1477A}. Pseudobulges, on the other hand, are believed to form via secular evolution processes within the disc, such as bar-driven gas inflows and subsequent central star formation, resulting in a bulge with disc-like properties \citep{2004ARA&A..42..603K,2008AJ....136..773F}. 
 
\citet{2013ApJ...767L..33V} conducted a systematic study of bulges in S0 galaxies by dividing them into pseudobulges and classical bulges. They revealed a preference for pseudobulges in fainter S0 galaxies, suggesting a link between bulge type and galaxy luminosity. Furthermore, they reported that the discs of pseudobulge hosts have, on average, a smaller scale length and fainter central surface brightness than their counterparts in classical bulge-hosting S0 galaxies. However, the central regions of classical bulges in S0 galaxies, particularly within a few parsecs of the center, remain relatively unexplored at high resolution. 
 
   High-resolution imaging, such as that provided by the HST, offers an opportunity to investigate the central regions of galaxies in unprecedented detail. Studies utilizing HST images have revealed a variety of central structures in S0 galaxies, including nuclear discs, rings, bars, and dust features \citep{2005AJ....129.2138L,2008AJ....135...20E}. These features can provide crucial clues about the formation history and evolutionary processes at play in the central regions of galaxies.

In the present work, we investigate the central region of classical bulges from \citet{2013ApJ...767L..33V}'s S0 sample within a few arcseconds of the center of the galaxy via high-resolution HST images. While various criteria have been proposed to distinguish between classical and pseudobulges, classification can be challenging, especially in the presence of complex structures or mixed stellar populations \citep{2013ARA&A..51..511K}.
High-resolution studies of the central regions of galaxies, such as the one presented here, are crucial for unravelling the intricacies of bulge formation and evolution. Our primary aim is to explore the nuclear morphology to better understand the formation mechanisms of classical bulges in S0 galaxies. By examining features such as dust lanes, nuclear discs, rings, and bars, we seek to detect signatures of violent processes, such as mergers, which are believed to be involved in the formation of classical bulges.
We have adopted standard concordance cosmology $H_{0}= 70 $ (km/s)/Mpc, $\Omega_{m}$ = 0.3, and $\Omega_{\lambda}$ = 0.7 throughout this paper. 

\section{An overview of methods used for classifying bulges}
\label{sec:review_bulge}

There are several methods available to differentiate classical bulges from pseudobulges, as outlined in a comprehensive review by \citet{2004ARA&A..42..603K}. These methods include the following: 
\begin{itemize}
\item identifying a boxy-shaped bulge, which is observable in edge-on galaxies, 
\item estimating kinematics characterized by rotational dominance, determined by measuring the ratio of rotational velocity to velocity dispersion ($V/\sigma$)
\item a departure from the Faber-Jackson relation with a decrease in velocity dispersion
\item recognising a prevalent population of Population 1 stars without any indications of recent merger activity
\end{itemize}

Applying any single criterion to a diverse sample leads to practical challenges. Gathering kinematic data requires spectroscopic observations, which can be time-consuming and expensive for large samples. Alternatively, detecting nuclear structures demands high-resolution images captured under excellent seeing conditions, a capability demonstrated by the Hubble Space Telescope \citep{2008AJ....136..773F}.

The Sérsic index is a critical parameter in distinguishing between pseudo bulges and classical bulges, a distinction frequently used in the literature. Pseudobulges typically exhibit a Sérsic index (denoted as ``n ") less than 2, whereas bulges with n values greater than or equal to 2 are categorized as classical bulges \citep{2008AJ....136..773F}. Importantly, however, the reported error bars associated with the Sérsic index can be substantial, sometimes reaching 20\% \citep{2013ApJ...767L..33V,2008MNRAS.384..420G}.

To address inherent uncertainties in Sérsic index determination, an alternative approach was introduced by \citet{2009MNRAS.393.1531G}. This method utilizes the Kormendy relation, an empirical correlation between the mean surface brightness within the effective radius $\left<\rm{\mu_b} (<r_{\rm{e}})\right>$  and the effective radius $r_{\rm{e}}$ on a logarithmic scale. The Kormendy relation, initially established for elliptical galaxies, provides a benchmark against which the structural properties of bulges can be compared. The bulges falling outside the $3\sigma$ lines from the best-fit Kormendy relation for elliptical galaxies are identified as pseudobulges, whereas bulges that adhere to the Kormendy relation within the $3\sigma$ limits are classified as classical bulges \citep{2009MNRAS.393.1531G}.

 \citet{2004ARA&A..42..603K} suggested that employing multiple criteria for bulge classification leads to more robust and reliable results. Building upon this approach, \citet{2013ApJ...767L..33V} adopted two specific criteria: (i) $n < 2$ and (ii) falling below the $3\sigma$ line of the Kormendy relation. Galaxies not meeting both criteria were classified as having classical bulges. This dual-criterion approach enhances confidence in the classification of both pseudo and classical bulges.

In the present study, we build upon these established methods and utilize high-resolution HST imaging in conjunction with 2D photometric decomposition to further explore the complex nature of bulges in S0 galaxies.



\subsection{Binomial Fractions, Wilson Intervals, and Significance Testing}
To statistically evaluate the uncertainties in the observed fractions and assess the significance of the differences between them, we report one sigma ($1\sigma$) equivalent uncertainty via the Wilson score interval \citep{wilson1927},
which provides superior coverage over the classical Wald
interval, particularly for small sample sizes and proportions
near 0 or 1 \citep{agresti1998, brown2001}. For a binomial
outcome with $x$ successes in $n$ trials, the sample proportion is $\hat{p} = x/n$. One-sigma ($1\sigma$) confidence intervals are computed via the Gaussian critical value $z = \Phi^{-1}(1 - \alpha/2)$, where $\alpha = 0.3173$ yields
$z = 1.000$, corresponding to a $68.27\%$ ($1\sigma$)
confidence level(no continuity correction is applied) 
  The lower and upper Wilson $1\sigma$ bounds are as follows:

{\small \[
\ell_{i} = \max\!\left(0,\;
\frac{\hat{p}_i + \frac{z^2}{2n_i} -
z\sqrt{\frac{\hat{p}_i(1-\hat{p}_i)}{n_i} +
\frac{z^2}{4n_i^2}}}{1 + \frac{z^2}{n_i}}\right),
u_{i} = \min\!\left(1,\; 
\frac{\hat{p}_i + \frac{z^2}{2n_i} +
z\sqrt{\frac{\hat{p}_i(1-\hat{p}_i)}{n_i} +
\frac{z^2}{4n_i^2}}}{1 + \frac{z^2}{n_i}}\right)
\]}

\noindent To quantify whether the classification
fractions differ significantly between the two samples,
we compute the confidence interval
on the difference $\delta = \hat{p}_1 - \hat{p}_2$ via the
Newcombe hybrid score method \citep{newcombe1998}, which
combines the individual Wilson bounds as follows:

\[
\text{lo}_{\delta} = \delta -
\sqrt{\,(\hat{p}_1 - \ell_1)^2 + (u_2 - \hat{p}_2)^2\,},
\qquad
\text{hi}_{\delta} = \delta +
\sqrt{\,(u_1 - \hat{p}_1)^2 + (\hat{p}_2 - \ell_2)^2\,}
\]

 \noindent where $\ell_i$ and $u_i$ are the lower and upper
$1\sigma$ Wilson bounds for group $i$. A difference is
statistically significant at the $1\sigma$ level if the
interval $[\text{lo}_{\delta},\,\text{hi}_{\delta}]$ excludes
zero.


\section{Data and preliminary analysis}
\label{sec:sample}
\subsection{The Sample}
\label{sec:parent_sample}

The present study is based on a sample of 185 S0 galaxies from \citet{2013ApJ...767L..33V}, who used 3.6-micron images from the {\it Spitzer Space Telescope}. The Spitzer data provide a robust characterization of the global bulge and disc components because they are minimally affected by dust extinction and trace the stellar mass distribution over larger spatial scales.
The median redshift of their sample is 0.005, with the highest redshift reaching 0.06. For a comprehensive understanding of their sample selection, data analysis, and bulge classification methods, please refer to the work of \citet{2013ApJ...767L..33V, 2015MNRAS.450..873V}. 

This work uses 158 S0 galaxies hosting classical bulges from \citet{2013ApJ...767L..33V}. Please refer to their paper for details on the classification of bulges, which we also outline in section \ref{sec:review_bulge}.
To obtain high-resolution images of the central regions of our classical bulge sample, we searched the {\it Hubble Legacy Archive}\footnote{\url{https://hla.stsci.edu/hlaview.html}} and found useful
  data for 102 S0 galaxies observed with the following instruments: WFPC2/PC (WFPC2 planetary Camera), ACS/WFC (wide field camera), NICMOS, and WFC3 (UVIS and IR).
Using standard concordance cosmology(see section \ref{introduction}), we obtained redshifts from the NASA/IPAC Extragalactic Database (NED).  The highest recorded redshift for this sample is now 0.02. We used this set of HST images observed in various HST filters for further analysis of the central region of classical bulges.

\vspace{1cm}
\bigskip
\begin{center}
\setlength{\tabcolsep}{2pt} 
\renewcommand{\arraystretch}{0.8} 

\begin{longtable}{ccccccc}
\caption{Featured Galaxy parameters} \\
\hline 
\multicolumn{1}{l}{\textbf{Galaxy}} & \multicolumn{1}{c}{\textbf{T}} & \multicolumn{1}{c}{\textbf{Dist}} & \multicolumn{1}{c}{\textbf{$M_{k}$}} & \multicolumn{1}{c}{\textbf{Bar}} & \multicolumn{1}{c}{\textbf{Instrument/Band}} & \multicolumn{1}{c}{\textbf{\textsc{ Group/Clr}}}  \\  
\multicolumn{1}{c}{(1)} & \multicolumn{1}{c}{(2)} & \multicolumn{1}{c}{(3)} & \multicolumn{1}{c}{(4)} & \multicolumn{1}{c}{(5)} & \multicolumn{1}{c}{(6)} & \multicolumn{1}{c}{(7)}  \\
\endfirsthead

\multicolumn{7}{c}%
{{\bfseries \tablename\ \thetable{} -- continued }} \\
 \hline 
\multicolumn{1}{l}{\textbf{Galaxy}} & \multicolumn{1}{c}{\textbf{T}} & \multicolumn{1}{c}{\textbf{Dist}} & \multicolumn{1}{c}{\textbf{$M_{k}$}} & \multicolumn{1}{c}{\textbf{Bar}} & \multicolumn{1}{c}{\textbf{Instrument/Band}} & \multicolumn{1}{c}{\textbf{Group/Clr}}  \\ 
\hline
\endhead

\hline \multicolumn{7}{r}{{ Continued.... }} \\ 
\endfoot

\endlastfoot
\hline
IC 2035 	&  	-2.6 	&	20.8 		&-20.92		&  	-- 	 & ACS/WFC F475W 	& Group of galaxies  \\
IC 5267 	&  	-2.9 	&	21.09 		&-16.76		&  	-- 	 & WFC2/PC F606W 	& NGC7582 Group \\
NGC 0059 &  	-2.0 	&	0.69 		&-19.25		&  	-- 	 & ACS/WFC F606W 	& NGC0045 Group\\
NGC 0193 &  	-2.9 	&	58.14 		&-23.27		&  	-- 	 & WFC2/PC F555W	& -- \\
NGC 0383 &  	-3.7 	&	68.59 		&-23.27		&  	-- 	 & WFC2/PC F555W,	& NGC383 Group \\
		&			&				&			&	 	 & NIC2 F160W		& \\
NGC 0385 &  	-2.0 	&	66.83 		&-23.95		&  	-- 	 & WFC3/UVIS F814W 	& NGC 0383 Group \\
NGC 0524 &  	-1.7 	&	29.88 		&-22.51		&  	-- 	 & WFC2/PC F555W	& NGC 0524 Group \\
NGC 0541 &  	-2.8 	&	73.08 		&-24.06		&  	-- 	 & WFC2/PC F555W 	& Abell 0194\\
NGC 0695 &  	-1.1 	&	135.08 		&-26.75		&  	-- 	 & ACS/WFC F435W,	 & NGC 0697 Group\\
		&			&				&			&	 	 & NIC2 F160W		& \\		
NGC 0838 &  	-2.6 	&	51.4 		&-21.61		&  	-- 	 & WFC2/WF F450,	 & HCG 016 Group \\
		&	&						&				&	 & NIC,NIC3 		& \\	
NGC 0839 &  	0.4 	&	51.76 		&-23.39		&  	-- 	 & WFC2/WF F450W, 	& HCG 016 Group \\
		&	&						&				&	 & NIC3 F187n		&	 \\	
NGC 0936 	& 0.6 	 	& 17.04 	& -20.14 	& Y 	& WFC2/PC F555W 	&	NGC936 Group \\
NGC 1032 &  	-3.4 	&	35.92 		&-21.25		&  	-- 	 & ACS/WFC F435W 	& -- \\
NGC 1291 &  	0.1 	&	10.51 		&-20.19		&  	Y 	 & ACS WFC F658n 	& -- \\
NGC 1316 &  	-0.7 	&	24.2 		&-22.32		&  	Y 	 & WFC2/PC F450W 	& Fornax I \\
NGC 1326 &  	0.0 	&	17.89 		&-24.0 		&  	Y 	 & WFC2/PC F555W, 	& Fornax I \\
		&			&				&			&	 	 & WFC2/PC F336W	& \\
NGC 1358 &  	-0.7 	&	55.42 		&-24.51		&  	Y 	 & WFC2/PC F606W 	& --\\
NGC 1366 &  	-3.0 	&	16.05 		&-20.44		&  	-- 	 & WFC2/PC F606W 	& Fornax I \\
NGC 1386 &  	0.9 	&	11.06 		&-19.66		&  	Y 	 & WFC2/PC F606W	& Fornax I  \\
NGC 1411 &  	-2.0 	&	13.0  		&-19.88		&  	-- 	 & WFC2/PC F606W	& NGC1433 Group \\
NGC 1461 &  	-0.8 	&	19.34 		&-21.6 		&  	-- 	 & WFC2/PC F300W 	& --\\
NGC 1482 &  	-1.6 	&	25.96 		&-22.0 		&  	-- 	 & WFC3/IR F110W 	& Eridanus Group \\
NGC 1553 &  	-2.0 	&	15.25 		&-17.71		&  	-- 	 & WFC2/PC F555W	& Dorado \\
NGC 2329 &  	-0.2 	&	84.0  		&-25.14		&  	-- 	 & WFC2/PC F555W	& Abell 0569 \\
NGC 2655 &  	0.4 	&	20.26 		&-22.03		&  	Y 	 & WFC2/PC F547W	& NGC2655	Group  \\
NGC 2681 &  	-1.0 	&	12.09 		&-21.17		&  	Y 	 & WFC3/IR F139m,	& NGC 2841 Group \\
		&			&				&			&	 	 & WFC2/PC F555W	& \\	
NGC 2787 &  	-1.2 	&	10.99 		&-20.68		&  	Y 	 & WFC2/PC F814W	& -- \\
NGC 2859 &  	0.3 	&	27.62 		&-22.8 		&  	Y 	 & ACS/WFC F658n 	& NGC 2859 Group\\
NGC 2950 &  	-2.0 	&	20.85 		&-21.67		&  	Y 	 & WFC2/PC F555W 	& Field galaxy \\
NGC 3081 &  	-0.3 	&	39.02 		&-20.51		&  	Y 	 & WFC2/PC F606W,	& -- \\
		&			&				&			&	 	 & WFC2/WF F336W	& \\
NGC 3115 &  	-2.1 	&	14.55 		&-19.04		&  	-- 	 & WFC2/PC F555W 	& NGC3115 Group \\
NGC 3245 &  	-1.5 	&	23.17 		&-23.63		&  	-- 	 & WFC2/PC F658n 	& NGC3245 Group \\
NGC 3414 &  	-0.4 	&	25.32 		&-18.95		&  	-- 	 & WFC2/PC F555W	& Field galaxy\\
NGC 3489 &  	0.2 	&	14.62 		&-20.4 		&  	Y 	 & WFC2/PC F555W	& Leo I  Group  \\
NGC 3593 &  	-3.2 	&	13.87 		&-19.93		&  	-- 	 & WFC2/PC F450W,	& Leo I Group\\
		&			&				&			&	 	 & NIC3 F187n		& \\
NGC 3607 &  	-0.9 	&	18.09 		&-21.41		&  	-- 	 & WFC2/PC F555W 	& NGC3607 Group \\
NGC 3801 &  	-1.9 	&	52.16 		&-20.84		&  	-- 	 & WFC2/PC F814W, 	& WBL 347\\
		&			&				&			&	 	 & WFC2/WF F555W	& \\	
NGC 3884 &  	-0.2 	&	103.68 		&-22.37		&  	-- 	 & WFC2/PC F547W 	& WBL 353 \\
NGC 3900 &  	-0.1 	&	30.05 		&-20.79		&  	-- 	 & WFC2/PC F606W	& -- \\
NGC 3945 &  	-1.2 	&	20.27 		&-22.11		&  	Y 	 & WFC2/PC F555W 	& NGC4125 Group  \\
NGC 3998 &  	-1.8 	&	17.37 		&-19.46		&  	-- 	 & WFC2/PC F547m	& Ursa Minor I N Group  \\
NGC 4026 &  	-2.1 	&	16.82 		&-21.4 		&  	-- 	 & WFC2/PC F555W	& Ursa Minor I N Group  \\
NGC 4111 &  	-2.1 	&	14.55 		&-19.31		&  	-- 	 & WFC2/PC F702W	& Ursa Minor I S Group  \\
NGC 4143 &  	-2.7 	&	16.84 		&-20.97		&  	Y 	 & WFC2/PC F606W 	& Ursa Minor I S Group \\
NGC 4150 &  	-1.8 	&	7.04  		&-18.13		&  	-- 	 & WFC2/PC F555W	& CVn I Group  \\
NGC 4203 &  	0.1 	&	19.4  		&-21.69		&  	Y 	 & WFC2/PC F555W	& Group member  \\	
NGC 4270 &  	-3.3 	&	38.25 		&-21.32		&  	-- 	 & WFC2/PC F606W	& NGC4268, \\
		 &              &               &           &        &                  & NGC4273 Group \\
NGC 4342 &  	-1.8 	&	15.76 		&-19.25		&  	-- 	 & WFC2/PC F555W	& Virgo  \\
NGC 4350 &  	-1.3 	&	21.89 		&-20.29		&  	-- 	 & WFC2/PC F300W 	& Virgo I\\
NGC 4371 &  	-0.5 	&	18.09 		&-21.07		&  	Y 	 & WFC2/PC F606W	& Virgo I \\
NGC 4385 & 	    -0.3 	&	35.55 		&-20.8 		&  	Y 	 & WFC2/PC F606W	& -- \\
NGC 4435 & 	    -2.4 	&	16.0  		&-21.14		&  	Y 	 & WFC2/PC F450W 	& Virgo I  \\
NGC 4459 & 	    -1.9 	&	21.69 		&-21.52		&  	-- 	 & WFC3/UVIS F225W, & Virgo I   \\
		 &			      &				  &			&		 &	WFC2/PC F814W	& \\	
NGC 4477 & 	    0.0 	&	23.78 		&-22.23		&  	Y 	 & WFC3/UVIS F606W,	&  Virgo I  \\
		&			&				&			&		 &	WFC2/PC F606W	& \\
NGC 4526 & 	-0.9 	&	13.61 		&-20.7 		&  	Y 	 & WFC2/PC F555W	& Virgo I \\
NGC 4570 & 	-1.6 	&	30.31 		&-23.97		&  	-- 	 & WFC2/PC F555W,	& Virgo  I\\
		&			&				&			&		 & WFC2/PC	F814W	& \\
NGC 4578 & 	0.4 	&	37.47 		&-22.02		&  	-- 	 & WFC2/PC F606W 	& Virgo I\\
NGC 4596 & 	-2.0 	&	31.72 		&-22.82		&  	Y  	 & WFC2/PC F606W 	& Virgo \\
NGC 4694 & 	-0.9 	&	21.16 		&-19.98		&  	-- 	 & WFC2/PC F606W	& Virgo I\\
NGC 4710 & 	-2.1 	&	20.2  		&-20.22		&  	-- 	 & ACS/WFC F475W 	& Virgo I\\
NGC 4866 & 	-1.4 	&	32.68 		&-21.92		&  	-- 	 & ACS/WFC F475W 	& --\\
NGC 5273 & 	-2.1 	&	18.48 		&-21.45		&  	-- 	 & WFC2/PC F547W 	& -- \\
NGC 5308 & 	-0.1 	&	29.97 		&-21.81		&  	-- 	 & WFC2/PC F555W	& NGC5322 Group  \\
NGC 5422 & 	-0.1 	&	27.96 		&-20.98		&  	-- 	 & WFC2/PC F450W 	& NGC5485 Group\\
NGC 5532 & 	-1.7 	&	109.28 		&-23.89		&  	-- 	 & WFC2/PC F702W	& -- \\				 
NGC 5587 & 	-1.9 	&	36.03 		&-21.98		&  	-- 	 & WFC2/PC F450W	& Field Galaxy \\
NGC 5631 & 	0.4 	&	29.15 		&-20.72		&  	-- 	 & WFC3/UVIS F475W 	& NGC5678 Group\\
NGC 5689 & 	-1.7 	&	32.56 		&-22.13		&  	Y 	 & WFC2/PC F450W	& NGC 5676 Group \\
NGC 5838 & 	-1.1 	&	20.62 		&-20.45		&  	-- 	 & WFC2/PC F450W	& NGC 5846 Group  \\
NGC 5866 & 	-1.8 	&	11.79 		&-19.34		&  	-- 	 & mos,ACS/ 		& NGC 5907 Group\\
		&			&				&			&		 &	WFC F435W		& \\
NGC 6684 & 	-1.8 	&	12.29 		&-21.6 		&  	Y 	 & WFC2/PC F555W	& NGC6744 Group   \\
NGC 7180 & 	-1.9 	&	13.21 		&-21.14		&  	-- 	 & ACS/WFC F606W 	& --\\
NGC 7252 & 	-1.9 	&	64.06 		&-22.73		&  	-- 	 & WFC2/PC F555W	& Merger remnant \\
NGC 7280 & 	-1.8 	&	21.27 		&-21.19		&  	Y 	 & NIC2 160W, 		& --\\
		&			&				&			&		 &	WFC2/PC F606W	& \\
NGC 7465 & 	-1.3 	&	22.89 		&-20.85		&  	Y 	 & NIC2 F160W,		& NGC 7448 Group \\
		&			&				&			&		 &	WFC2/PC F606W	& \\
NGC 7743 & 	0.6  	&	19.0 		&-21.67		&  	Y 	 & WFC2/PC F547W	& -- \\

\hline 

\caption*{Note:-The table presents parameters for the featured galaxy, where column (1) lists the galaxy name, column (2) provides the morphological classification from the RC3 catalog, column (3) indicates the distance of the galaxy in Megaparsecs (Mpc) taken from the NASA Extragalactic Database (NED), column (4) displays the absolute magnitude in the K band from \citet{2013ApJ...767L..33V}, column (5) denotes the presence of a global bar in the galaxy from \citet{2013ApJ...767L..33V}, column (6) contains information about the HST instrument and filter for each downloaded image, and column (7) presents details of the  galaxy environment extracted from NED and SIMBAD.} 
\label{tab:featured_list} \\

\end{longtable}

\end{center}

\setlength{\tabcolsep}{2pt} 
\renewcommand{\arraystretch}{0.2} 

\begin{table}[!htb]
\centering
\caption{Featureless Galaxy Parameters}
\scriptsize
\begin{tabular}{lcccccc}
\hline
\textbf{Galaxy} 	& 	\textbf{T} 		& \textbf{Distance}	& \textbf{$M_{k}$}	&   \textbf{Bar}  & \textbf{Instrument/Band}	& \textbf{Group/Cluster} \\
		& 			& (Mpc)			&			&(Global)&					& \\	
(1)     &   (2)     &   (3)             &   (4)     & (5)   &   (6)             &   (7) \\      
\hline

ESO 507-045  & -3.0 	 	& 74.16 	& -23.05 	& -- 	& WFC2/PC F814W		&	-- \\
IC 0335  	& -2.1 	 	& 21.72 	& -20.82 	& -- 	& ACS/WFC F606W 	&	Fornax I\\
NGC 0474 	& -3.6 	 	& 28.58 	& -20.84 	& -- 	& WFC2/PC F555W		&	NGC 0467 Group,  \\
			&			&			&			&		&					&	NGC 0467,0470,0474\\			
NGC 0507 	& -1.2 	 	& 66.44 	& -23.35 	& -- 	& WFC2/PC F555W		&	NGC 0507 Group  \\
NGC 0545 	& -1.2 	 	& 71.89 	& -23.29 	& -- 	& WFC2/PC F814W		&	Abell 0194 \\
NGC 1023 	& -2.4 	 	& 6.17  	& -18.2 	& -- 	& WFC2/PC F814W		&	NGC1023 Group \\
NGC 1596 	& -2.0 	 	& 21.52 	& -23.54 	& -- 	& WFC2/PC F300W 	&	Dorado Group\\
NGC 2300 	& -3.0 	 	& 26.8  	& -21.95 	& -- 	& WFC2/PC F555W 	&	NGC2300 group \\
NGC 2549 	& -2.2 	 	& 16.51 	& -20.95 	& -- 	& WFC2/PC F702W		&	--  \\
NGC 3065 	& -2.9 	 	& 29.35 	& -21.49 	& -- 	& WFC2/PC F702W 	&	--\\
NGC 3941 	& -1.2 	 	& 17.03 	& -17.11 	& Y 	& WFC2/PC F300W 	&	NGC3941 Group\\
NGC 4262 	& -1.3 	 	& 24.11 	& -21.23 	& Y 	& ACS/WFC F475W 	&	Virgo I\\
NGC 4267 	& -2.0 	 	& 19.35 	& -21.1 	& Y 	& WFC2/PC F300W		&	Virgo I\\
			&			&			&			&		& ACS/WFC F475W		&	\\
NGC 4382 	& -1.4 	 	& 14.96 	& -15.55 	& -- 	& WFC2/PC F814W 	&	Virgo I \\
NGC 4425 	& -0.9 	 	& 31.74 	& -20.32 	& -- 	& WFC2/PC F300W 	&	Virgo I\\
NGC 4442 	& 0.0 	 	& 12.61 	& -20.25 	& Y 	& ACS/WFC F475W 	&	Virgo I\\
NGC 4528 	& 1.5 	 	& 24.39 	& -20.5 	& -- 	& WFC2/PC F300W 	&	Virgo \\
			&			&			&			&		& ACS/WFC F475W		&	\\
NGC 4612 	& -0.6 	 	& 30.1  	& -21.62 	& Y 	& WFC2/PC F606W 	&	Virgo I \\
NGC 4638 	& 0.0 	 	& 21.09 	& -19.57 	& -- 	& ACS/WFC F475W 	&	Virgo I\\
NGC 4659 	& -2.0 	 	& 11.25 	& -19.11 	& -- 	& WFC2/PC F606W		&	Virgo I  \\
NGC 4754 	& -2.8 	 	& 23.84 	& -22.16 	& Y 	& WFC2/PC F300W 	&	Virgo I\\
			&			&			&			&		& ACS/WFC			&	\\
NGC 5854 	& -1.7 	 	& 26.44 	& -22.54 	& -- 	& WFC2/PC F450W		&	NGC 5846 Group\\
NGC 6278 	& -2.8 	 	& 40.44 	& -21.36 	& -- 	& WFC2/PC F702W		&	NGC 6278 Group  \\
NGC 6703 	& -2.6 	 	& 30.45 	& -21.89 	& -- 	& WFC2/PC F555W		&	-- \\
NGC 7079 	& -1.3 	 	& 35.36 	& -22.5  	& Y 	& WFC2/PC F300W 	&	NGC 7079 Group\\
UGC 04551 	& -2.2 	 	& 26.91 	& -19.47 	& -- 	& WFC2/PC F702W		&	-- \\
\hline
\end{tabular}
\caption*{Note:-The table presents parameters of the featureless galaxy, where column (1) lists the galaxy name, column (2) provides the morphological classification from the RC3 catalog, column (3) indicates the distance of the galaxy in Megaparsecs (Mpc) taken from the NASA Extragalactic Database (NED), column (4) displays the Absolute magnitude in K band from \citep{2013ApJ...767L..33V}, column (5) denotes the presence of a global bar in the galaxy from \citep{2013ApJ...767L..33V}, column (6) contains information about the HST instrument and filter for each downloaded image, and column (7) presents details of the galaxy environment extracted from NED and SIMBAD.}
\label{tab:smooth_list}
\end{table}


\subsection{Visual morphology of the central region from HST images}
\label{sec:vis_mor}
 We conducted a detailed visual inspection of HST images to study the morphological features present within the central 10 arcsecond regions($10^{\prime\prime}$). For consistency, we examined a fixed $10^{\prime\prime}\times10^{\prime\prime}$ region centered on each galaxy
(see figure: \ref{fig:ex_feature}, \ref{fig:ex_smooth}). These $10^{\prime\prime}$  correspond to different physical scales depending on the distance of each galaxy (see Table \ref{featured_sample}). Importantly, the features we identified are strictly confined to the defined region, and our focus is on exploring the presence of various features, not on studying their physical extent, which we will present elsewhere. 
A given galaxy may harbour numerous morphological features within its central region. However, owing to our small observational window and the subjective nature of visual inspection, only a subset of features was identified for galaxies, and in this study the reported percentages are calculated independently for each feature category.

Importantly, a robust assessment of the effects of galaxy inclination on the detectability of central morphological features lies beyond the scope of the present work. Inclination-dependent projection effects can influence the identification of features such as nuclear rings, dust lanes, and nuclear spiral structures. However, we cannot establish whether these effects influence the featured and featureless populations similarly, and therefore cannot exclude the possibility of an inclination-related bias in our morphological classification and comparative analysis. A systematic assessment of this limitation would require a dedicated inclination-dependent analysis, ideally supported by complementary kinematic data, such as rotation curves and stellar velocity dispersion measurements. We therefore acknowledge inclination-dependent detectability as a limitation of the present study and defer its quantitative investigation to future work.

\begin{figure}
        \centering
        \includegraphics[width=6.6cm]{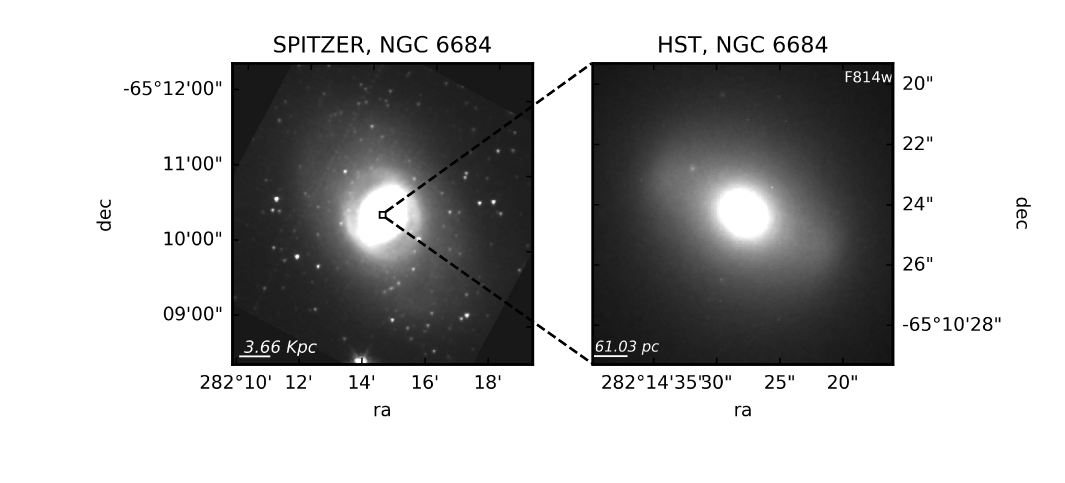}
        \includegraphics[width=6.3cm]{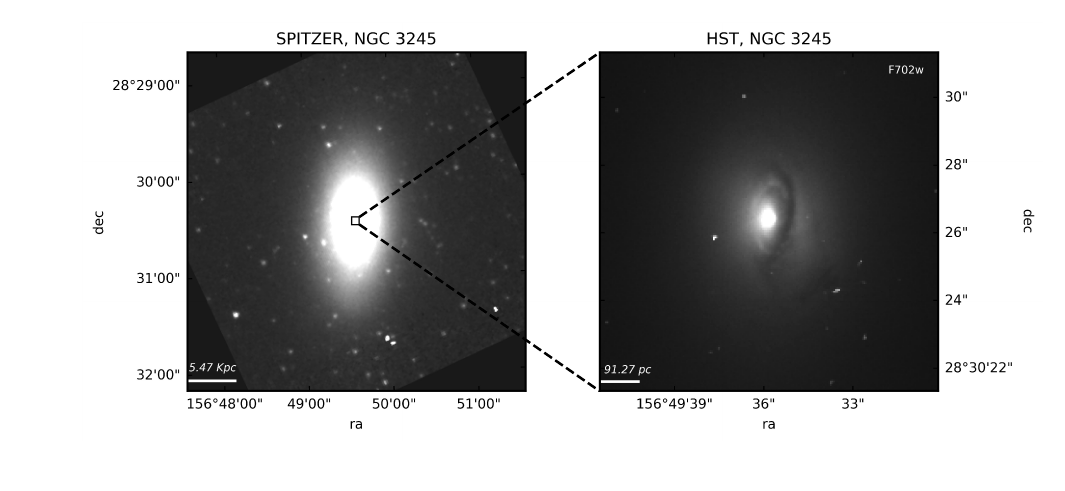}
        \includegraphics[width=6.3cm]{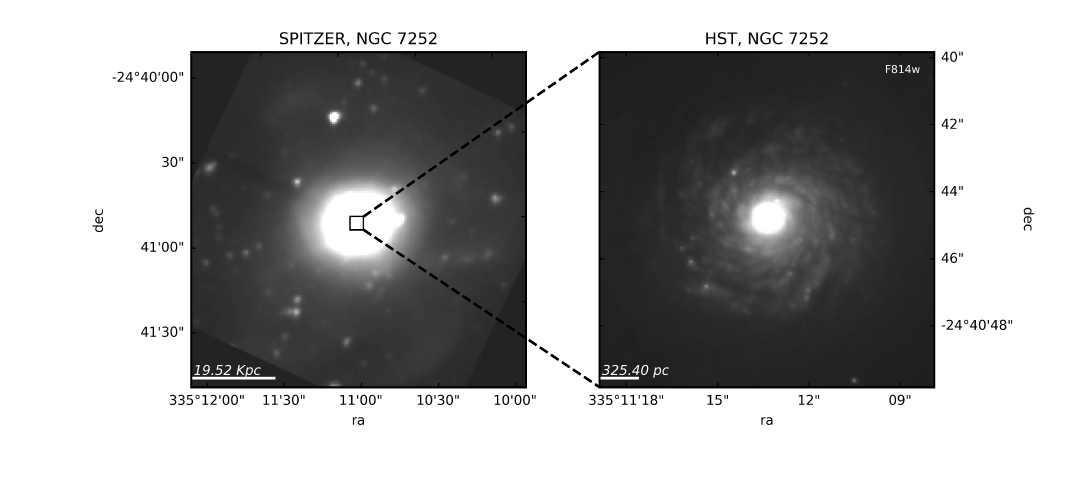}
        \includegraphics[width=6.3cm]{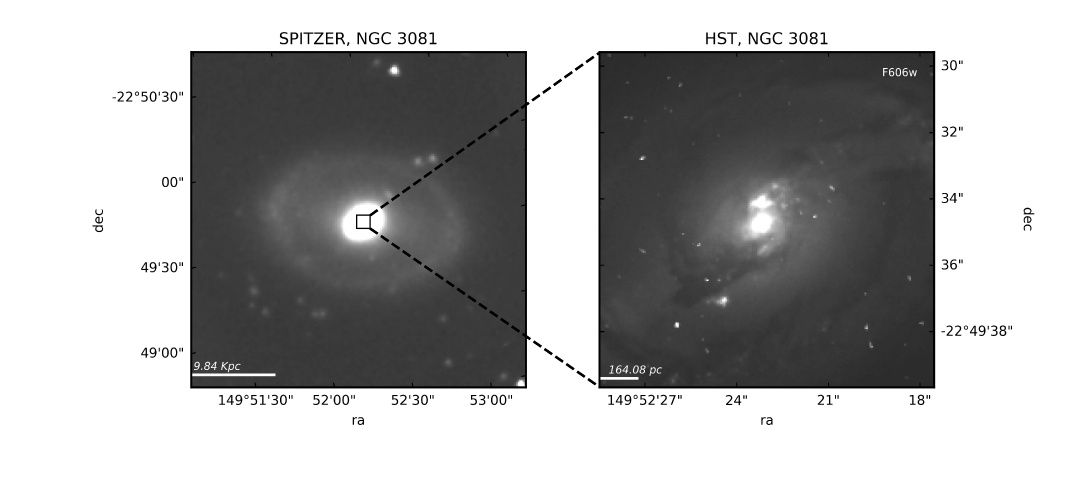}
        \includegraphics[width=6.3cm]{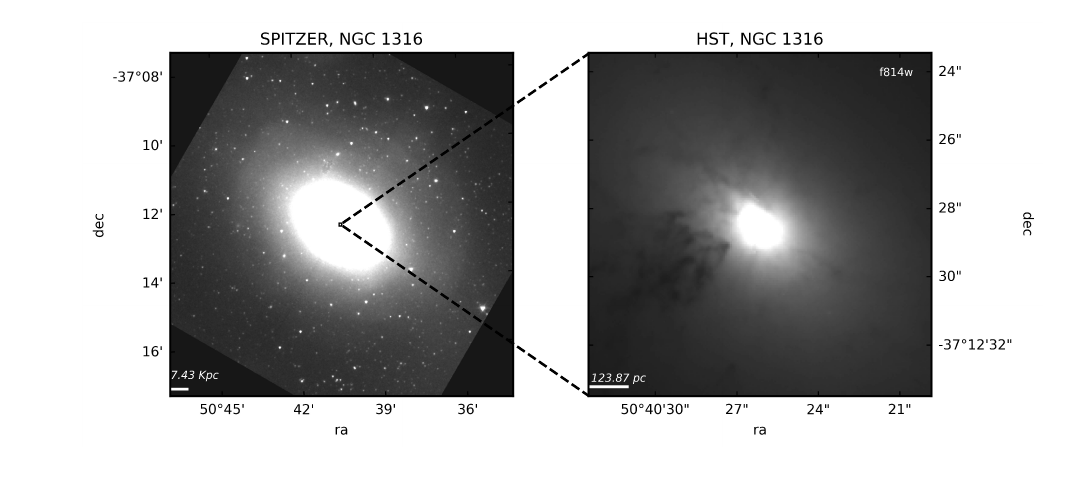}
        \includegraphics[width=6.3cm]{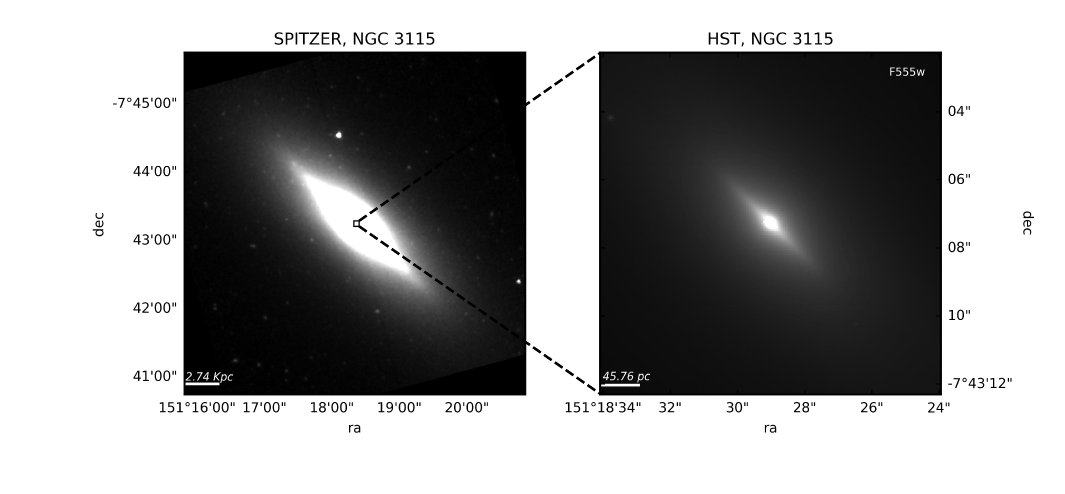}
       \caption{In each image pair {\bf left panel:-}   3.6-micron  galaxy image  from Spitzer, {\bf right panel:-}  HST WFC2/PC  image: This image displays the central (10 arcseconds(black box)) region of the galaxy. In the HST image,  NGC 6684 shows a nuclear bar, NGC 3245 has a nuclear ring, and NGC 7252 has a nuclear spiral arm. In contrast, NGC 3081 is a knot, and NGC 1316 is characterized by dust at the center of the galaxy.}
        \label{fig:feature_image}
    \end{figure}

\begin{figure}[!htb]
        \centering
    \includegraphics[width=7.5cm]{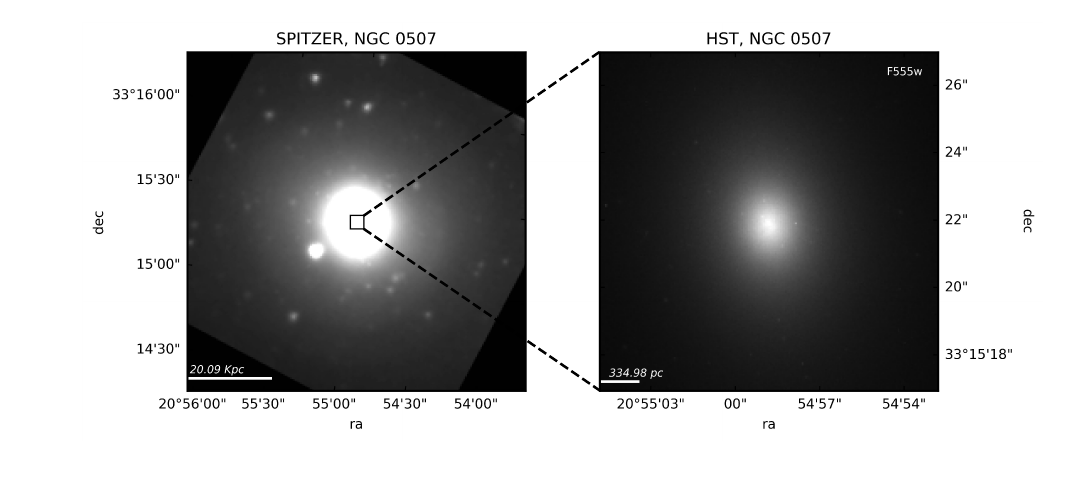}
        \caption{The central region(10") of NGC 0507 is featureless. {\bf Left Panel:-} 3.6-micron galaxy image from Spitzer, {\bf Right Panel:-}  HST WFC2/PC image, which  displays  the central (10 arcseconds(black box) region of the galaxy.}
        \label{fig:smooth_image}
    \end{figure}

 Our examination revealed a variety of morphological structures, including dust lanes and patches, nuclear discs, rings, bars, and spiral arms. Based on these observed features, we classified the classical bulge galaxies into two distinct categories: (i) \emph{featureless classical bulges}, comprising approximately 25\% of our sample (26/102), and (ii) \emph{featured classical bulges}, comprising approximately 75\% (76/102), which exhibit central structures such as dust lanes, nuclear discs, rings, bars, and spiral arms. For illustration, Figure \ref{fig:feature_image} shows six examples of featured central regions in the classical bulge within 10 arcseconds. The images show that NGC 6684 has a nuclear bar, NGC 3245 has a nuclear ring, NGC 7252 has a nuclear spiral arm, NGC 3081 has a knot, NGC 1316 has a dust lane, and NGC 3115 has a central disc. Similarly,  Figure \ref{fig:smooth_image} shows NGC 0507 as an example of a featureless central region. 

In our sample $\sim$8\% (6/76) of the featured bulges have a nuclear bar, $\sim$ 17\% (13/76) have nuclear ring structure,  $\sim$ 12\% (9/76) have nuclear spiral structures accompanying the dust lanes or patches, $\sim$ 7\% (5/76) have bright nuclear discs, with no trace of dust, and $\sim$17\% (13/76) have stellar knots. The presence of dust is the most common feature, accounting for $\sim$86\% (65/76)  of featured classical bulges.

 We provide the basic parameters of our sample galaxies in Table  \ref{tab:featured_list} for featured classical bulges and in Table  \ref{tab:smooth_list} for featureless classical bulges. These parameters include Hubble T type, galaxy distances in Mpc, absolute K-band magnitudes from \citet{2013ApJ...767L..33V}, the presence of a global bar from \citet{2013ApJ...767L..33V}, HST instrument and filter information, and the environmental context extracted from the NASA Extragalactic Database (NED)\footnote{\url{http://ned.ipac.caltech.edu/}} and Set of Identifications, Measurements, and Bibliography for Astronomical Data (SIMBAD) \footnote{\url{https://simbad.u-strasbg.fr/}} . A summary of the features observed in HST images, along with the occurrence of dust, is given in Table \ref{featured_sample}. In  Appendix \ref{2d_result_app} , the two-dimensional fitting results for the HST images of S0 and elliptical galaxies are presented in Tables  A1 and A2, respectively.

\subsubsection{Barred and unbarred}
\label{barred}

\citet{2013ApJ...767L..33V} provide information on the presence of a global bar (barred galaxies)  in galaxies through their analysis of Spitzer images. Here, we use the term "global bar" to distinguish it from the nuclear bars observed in the HST images of the classical bulges. A majority, $\sim$64\% (49/76), of our featured classical bulges are globally unbarred (unbarred galaxies), whereas $\sim$36\% (27 /76) host global bars. In contrast, the featureless sample shows that $\sim$27\% (7/26 ) of classical bulges have a global bar, and $\sim$73\% (19/26) are unbarred.  The fractions of global barred and unbarred galaxies show that they do not differ significantly between featured and featureless classical bulges.


\subsubsection{Group/cluster and field galaxies}
\label{clr}

We obtained information about the environment of our sample galaxies from the NED and SIMBAD. We find that approximately 76\% (58/76) of our featured classical bulges are located in group or cluster environments, whereas approximately 24\% (18/76) are in the field. Similarly, approximately 81\% (21/26) of featureless classical bulges reside in groups or clusters, and approximately 19\% (5/26) are field galaxies. The environmental fractions show that they are strikingly similar between the two populations.

To test whether these featured and featureless S0 classical bulge populations differ systematically in their morphological and environmental properties (in sections \ref{barred} and \ref{clr}), we applied the Wilson–Newcombe hybrid score method at the 1$\sigma$ confidence level (z=1.000, 68.27\%) to two independent comparisons: global bar presence or absence (barred vs unbarred) and the galaxy environment (group/cluster vs field). Table \ref{tab:wilson_newcombe} presents the Newcombe confidence intervals ($\Delta$CIs) for the differences between featured and featureless fractions. In all cases, $\Delta$CI include zero, indicating no statistically significant differences. The lack of statistically significant difference in the corresponding fractions suggests that the occurrence of central morphological features is not strongly associated with
global bar presence or large-scale environment (group/cluster vs field) within the limitations of our sample.

To assess the robustness of our results, we also evaluated the differences at the 2$\sigma$ confidence level (95\%, z = 1.96). The results remain consistent with those obtained at the 1$\sigma$ confidence level, with no statistically significant differences between featured and featureless bulges in any of the comparisons. For brevity, we present only the (1$\sigma$) confidence intervals in this paper.

 
Our analysis shows that the observed central structures may instead reflect a combination of stochastic processes, such as individual evolutionary histories, local gas conditions, and minor perturbations, together with internal secular processes such as bar-driven inflows and disk instabilities \citep{2004ARA&A..42..603K, 2005MNRAS.358.1477A}. However, complementary kinematic data are required to determine the relative contributions of secular evolution and environmental processes to the observed nuclear morphology.


    \hfill



\begin{center}
\setlength{\tabcolsep}{7pt}
\renewcommand{\arraystretch}{0.7} 
\scriptsize

\begin{longtable}{cccccccc}

\caption{Central region of the Featured galaxies} \\
\hline
\multicolumn{1}{c}{\textbf{Galaxy}}  & \multicolumn{1}{c}{\textbf{Bar}}  & \multicolumn{1}{c}{\textbf{Ring}} & \multicolumn{1}{c}{\textbf{Spiral}} & \multicolumn{1}{c}{\textbf{Knot}} & \multicolumn{1}{c}{\textbf{Disc}} & \multicolumn{1}{c}{\textbf{Dust}} & \multicolumn{1}{c}{\textbf{Central Region}} \\ 
&&&&&&&\multicolumn{1}{c}{\textbf{(10") in Parsec)}} \\
\multicolumn{1}{c}{(1)} & \multicolumn{1}{c}{(2)} & \multicolumn{1}{c}{(3)} & \multicolumn{1}{c}{(4)} & \multicolumn{1}{c}{(5)} & \multicolumn{1}{c}{(6)} & \multicolumn{1}{c}{(7)} & \multicolumn{1}{c}{(8)}  \\

\endfirsthead

\multicolumn{8}{c}%
{{\bfseries \tablename\ \thetable{} -- Continued }} \\
 \hline 
\multicolumn{1}{c}{\textbf{Galaxy}}  & \multicolumn{1}{c}{\textbf{Bar}}  & \multicolumn{1}{c}{\textbf{Ring}} & \multicolumn{1}{c}{\textbf{Spiral}} & \multicolumn{1}{c}{\textbf{Knot}} & \multicolumn{1}{c}{\textbf{Disc}} & \multicolumn{1}{c}{\textbf{Dust}} & \multicolumn{1}{c}{\textbf{Central Region}}  \\ 
&&&&&&&\multicolumn{1}{c}{\textbf{(10")in Parsec)}} \\
\multicolumn{1}{c}{(1)} & \multicolumn{1}{c}{(2)} & \multicolumn{1}{c}{(3)} & \multicolumn{1}{c}{(4)} & \multicolumn{1}{c}{(5)} & \multicolumn{1}{c}{(6)} & \multicolumn{1}{c}{(7)} & \multicolumn{1}{c}{(8)} \\ 
\hline
\endhead
\hline \multicolumn{7}{r}{{ Continued.... }} \\ 
\endfoot
\endlastfoot
\hline

IC 2035  &	 Y    	&	$\_$ 	&	$\_$ 		&	$\_$	& 	$\_$	& 	patches		&	1028.3	     \\
IC 5267  &	$\_$ 	&	$\_$ 	&	$\_$ 		&	$\_$	& 	$\_$	& 	lane  		&	1177.5      \\
NGC 0059 &	$\_$ 	&	$\_$ 	&	$\_$ 		&	Y   	&	$\_$	& 	patches		&	250.8     \\
NGC 0193 &	$\_$ 	&	$\_$ 	&	$\_$ 		&	$\_$	& 	$\_$	& 	lane		&	3001.7        \\
NGC 0383 &	$\_$ 	&	Y    	&	$\_$ 		&	$\_$	& 	$\_$	& 	$\_$		&	3457.0       \\
NGC 0385 &	$\_$ 	&	Y    	&	$\_$ 		&	$\_$	& 	$\_$	& 	rings		&	3375.3       \\
NGC 0524 &	$\_$ 	&	Y    	&	$\_$ 		&	$\_$	& 	$\_$	& 	$\_$		&	1648.9       \\
NGC 0541 &	$\_$ 	&	Y    	&	$\_$ 		&	$\_$	& 	$\_$	& 	ring		&	3673.8        \\
NGC 0695 &	$\_$ 	&	$\_$ 	&	Y      		&	Y    	&	$\_$	& 	Y           &	6480.5	\\
NGC 0838 &	$\_$ 	&	$\_$ 	&	Y      		&	Y    	&	$\_$	& 	$\_$ 		&	2624.3      \\
NGC 0839 &	$\_$ 	&	$\_$ 	&	$\_$ 		&	Y    	&	$\_$	& 	lane		&	2640.4        \\
NGC 0936 &  $\_$    &   $\_$    &   $\_$        &   $\_$    &   $\_$    &   lane 		&	986.6       \\     
NGC 1032 &	$\_$ 	&	$\_$ 	&	$\_$ 		&	$\_$	& 	$\_$	& 	disc		&	1878.6        \\
NGC 1291 &	$\_$ 	&	$\_$ 	&	$\_$ 		&	$\_$	& 	$\_$	& 	patches 	&	579.3    \\
NGC 1316 &	$\_$ 	&	$\_$ 	&	$\_$ 		&	$\_$	& 	$\_$	& 	lane		&	1238.6        \\
NGC 1326 &	$\_$ 	&	Y    	&	$\_$ 		&	Y   	&	$\_$	& 	Y 			&	937.4          \\
NGC 1358 &	$\_$ 	&	$\_$ 	&	$\_$ 		&	$\_$	& 	$\_$	& 	patches		&	2745.0     \\
NGC 1366 &	$\_$ 	&	$\_$ 	&	$\_$ 		&	$\_$	& 	$\_$	& 	patches 	&	849.0    \\
NGC 1386 &	$\_$ 	&	$\_$ 	&	$\_$ 		&	$\_$	& 	$\_$	& 	lane 		&	599.9       \\
NGC 1411 &	$\_$ 	&	$\_$ 	&	$\_$ 		&	$\_$	& 	$\_$	& 	patches		&	678.2     \\
NGC 1461 &	$\_$ 	&	$\_$ 	&	$\_$ 		&	$\_$	& 	$\_$	& 	disc 		&	1009.2       \\
NGC 1482 &	$\_$ 	&	$\_$ 	&	Y    		&	 Y  	&  	$\_$	& 	Y  			&	1316.4         \\
NGC 1553 &	$\_$ 	&	$\_$ 	&	$\_$ 		&	$\_$	& 	y   	&	lane 		&	744.17       \\
NGC 2329 &	$\_$ 	&	Y    	&	$\_$ 		&	$\_$	& 	$\_$	& 	ring		&	3919.7        \\
NGC 2655 &	$\_$ 	&	$\_$ 	&	$\_$ 		&	$\_$	& 	$\_$	& 	lane		&	964.0        \\
NGC 2681 &	$\_$ 	&	$\_$ 	&	Y    		&	$\_$	& 	$\_$	&	 Y			&	478.2          \\
NGC 2787 &	$\_$ 	&	Y    	&	$\_$ 		&	$\_$	& 	$\_$	& 	ring 		&	480.3       \\
NGC 2859 &	$\_$ 	&	$\_$ 	&	$\_$ 		&	$\_$	& 	$\_$	& 	lane		&	1160.9        \\
NGC 2950 &	 Y    	&	$\_$ 	&	$\_$ 		&	$\_$	& 	$\_$	& 	Y 			&	910.7          \\
NGC 3081 &	$\_$ 	&	$\_$ 	&	Y    		&	 Y  	&  	$\_$	& 	Y  			&	1640.7         \\
NGC 3115 &	$\_$ 	&	$\_$ 	&	$\_$ 		&	$\_$	& 	Y   	&	$\_$		&	474.1       \\
NGC 3245 &	$\_$ 	&	Y    	&	$\_$ 		&	$\_$	& 	$\_$	& 	lane 		&	912.7       \\
NGC 3414 &	$\_$ 	&	$\_$ 	&	$\_$ 		&	$\_$	& 	$\_$	& 	Y 			&	1011.2          \\
NGC 3489 &	$\_$ 	&	$\_$ 	&	$\_$ 		&	$\_$	& 	$\_$	& 	lane		&	467.9        \\
NGC 3593 &	$\_$ 	&	$\_$ 	&	$\_$ 		&	Y   	&	$\_$	& 	Y			&	430.7           \\
NGC 3607 &	$\_$ 	&	$\_$ 	&	Y	 		&	$\_$	& 	$\_$	& 	lane		&	641.2 \\
NGC 3801 &	$\_$ 	&	$\_$ 	&	$\_$ 		&	$\_$	& 	$\_$	& 	lane      	&	2265.4  \\
NGC 3884 &	$\_$ 	&	$\_$ 	&	$\_$ 		&	$\_$	& 	$\_$	& 	lane        &	4666.8\\
NGC 3900 &	$\_$ 	&	$\_$ 	&	$\_$ 		&	$\_$	& 	$\_$	& 	patches  	&	1236.6   \\
NGC 3945 &	$\_$ 	&	$\_$ 	&	$\_$ 		&	$\_$	& 	$\_$	& 	patches		&	881.9     \\
NGC 3998 &	$\_$ 	&	$\_$ 	&	$\_$ 		&	$\_$	& 	$\_$	& 	Y 			&	723.5          \\
NGC 4026 &	$\_$ 	&	$\_$ 	&	$\_$ 		&	$\_$	& 	$\_$	& 	lane		&	680.3        \\
NGC 4111 &	Y    	&	$\_$ 	&	$\_$ 		&	$\_$	& 	$\_$	& 	lane		&	544.3        \\
NGC 4143 &	$\_$ 	&	$\_$ 	&	$\_$ 		&	$\_$	& 	$\_$	& 	patches		&	653.5     \\
NGC 4150 &	$\_$ 	&	$\_$ 	&	$\_$ 		&	$\_$	& 	$\_$	& 	lane		&	143.1        \\
NGC 4203 &	$\_$ 	&	$\_$ 	&	$\_$ 		&	$\_$	& 	$\_$	& 	ring		&	748.2        \\
NGC 4270 &	$\_$ 	&	$\_$ 	&	$\_$ 		&	$\_$	& 	$\_$	& 	Y 			&	1597.9          \\
NGC 4342 &	$\_$ 	&	$\_$ 	&	$\_$ 		&	$\_$	& 	Y   	&	$\_$ 		&	525.7      \\
NGC 4350 &	$\_$ 	&	$\_$ 	&	$\_$ 		&	$\_$	& 	$\_$	& 	disc		&	834.6        \\
NGC 4371 &	$\_$ 	&	Y    	&	$\_$ 		&	$\_$	& 	$\_$	& 	Y			&	643.2          \\
NGC 4385 &	$\_$ 	&	$\_$ 	&	$\_$ 		&	Y   	&	$\_$	& 	lane        & 1469.5 \\
NGC 4435 &	$\_$ 	&	Y    	&	$\_$ 		&	$\_$	& 	$\_$	& 	disc        & 546.3\\
NGC 4459 &	$\_$ 	&	Y    	&	$\_$ 		&	Y   	&	$\_$	& 	Y           & 822.3\\
NGC 4477 &	$\_$ 	&	$\_$ 	&	Y	 		&	$\_$	& 	$\_$	& 	lane        & 920.9 \\
NGC 4526 &	$\_$ 	&	Y    	&	$\_$ 		&	Y   	&	$\_$	& 	disc		&	426.6        \\
NGC 4570 &	$\_$ 	&	$\_$ 	&	$\_$ 		&	$\_$	& 	Y   	&	$\_$ 		&	1228.4      \\
NGC 4578 &	$\_$ 	&	$\_$ 	&	$\_$ 		&	$\_$	& 	$\_$	& 	patches		&	1571.5     \\
NGC 4596 &	$\_$ 	&	$\_$ 	&	Y 	        &	$\_$	& 	$\_$	& 	$\_$		&	1352.0       \\
NGC 4694 &	$\_$ 	&	$\_$ 	&	$\_$ 		&	Y   	&	$\_$	& 	lane		&	831.6        \\
NGC 4710 &	$\_$ 	&	$\_$ 	&	$\_$ 		&	$\_$	& 	$\_$	& 	lane/disc	&	791.0   \\
NGC 4866 &	$\_$ 	&	$\_$ 	&	$\_$ 		&	$\_$	& 	$\_$	& 	patches		&	1359.3     \\ 
NGC 5273 &	$\_$ 	&	$\_$ 	&	$\_$ 		&	$\_$	& 	$\_$	& 	lane 		&	746.2       \\
NGC 5308 &	$\_$ 	&	$\_$ 	&	$\_$ 		&	$\_$	& 	Y   	&	$\_$		&	1371.5       \\
NGC 5422 &	$\_$ 	&	$\_$ 	&	$\_$ 		&	$\_$	& 	$\_$	& 	lane		&	1263.2        \\
NGC 5532 &	$\_$ 	&	$\_$ 	&	$\_$ 		&	$\_$	& 	$\_$	& 	disc		&	4978.1        \\
NGC 5587 &	$\_$ 	&	$\_$ 	&	$\_$ 		&	$\_$	& 	$\_$	& 	lane		&	1571.5        \\
NGC 5631 &	$\_$ 	&	$\_$ 	&	$\_$ 		&	$\_$	& 	$\_$	& 	patches		&	1334.7     \\
NGC 5689 &	$\_$ 	&	$\_$ 	&	$\_$ 		&	$\_$	& 	$\_$	& 	lane/disc	&	1481.8   \\
NGC 5838 &	$\_$ 	&	Y    	&	$\_$ 		&	$\_$	& 	$\_$	& 	ring		&	863.4        \\
NGC 5866 &	$\_$ 	&	$\_$ 	&	$\_$ 		&	$\_$	& 	$\_$	& 	lane		&	521.6        \\
NGC 6684 &	Y   	&	$\_$ 	&	$\_$ 		&	$\_$	& 	$\_$	& 	$\_$		&	610.3       \\
NGC 7180 &	$\_$ 	&	$\_$ 	&	Y        	&	$\_$	& 	$\_$	& 	$\_$ 		&	853.1   	\\
NGC 7252 &	$\_$ 	&	$\_$ 	&	Y       	&	Y   	&	$\_$	& 	$\_$      	&	3253.7 \\
NGC 7280 &	Y   	&	$\_$ 	&	$\_$ 		&	$\_$	& 	$\_$	& 	lane 		&	1269.3       \\
NGC 7465 &	Y   	&	$\_$ 	&	$\_$ 		&	$\_$	& 	$\_$	& 	lane 		&	1351.1       \\
NGC 7743 &	$\_$ 	&	$\_$ 	&	Y       	&	$\_$	& 	$\_$	& 	patches		&	1167.0     \\
\hline                                               

\caption*{Note: The table depicts the observed visual nuclear morphology, which appears in the 10-arcsecond region from the center of the galaxy images. The galaxy name is listed in column 1, followed by columns showing central galaxy features, namely Nuclear bar, Nuclear ring, Nuclear spiral structure, Stellar Knot, Nuclear disc, Nuclear dust lane, and Column 8 provides the estimated physical area (nuclear features) within the central 10 arcseconds.}
\label{featured_sample}
\end{longtable}

\end{center}



\subsection{Luminosity Dependence}
\label{sec:lum_dep}
\begin{figure}[!ht]
\begin{center}
\includegraphics[width=8cm]{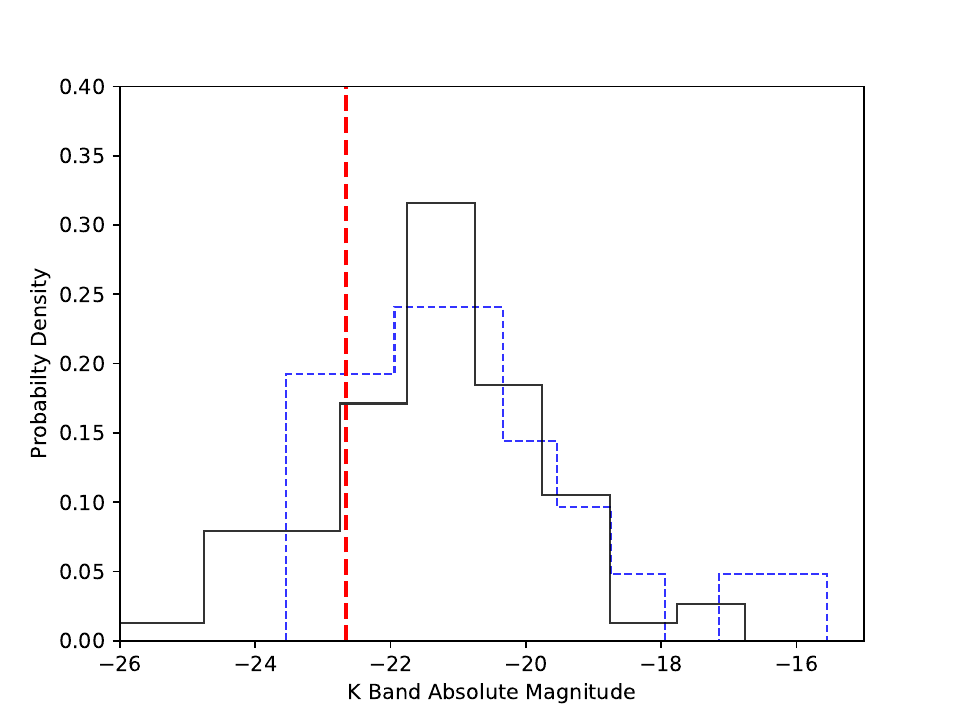}
\end{center}

\caption{The histogram plot illustrates the luminosity distribution in the total absolute magnitude of the K Band, taking into account both the featured and featureless S0 galaxies. The horizontal red line represents the Absolute magnitude of -22.66 in the K band, which serves as a division line between the faint and bright classes of galaxies \citet{2013ApJ...767L..33V}. The dotted blue line represents the featureless sample, whereas the dark black line represents the featured sample.}
\label{fig:luminosity1}	
\end{figure}

\citet{2013ApJ...767L..33V}  showed that pseudobulges in their sample are mostly faint by applying a cutoff threshold of -22.66 in the absolute magnitude of the K-band to divide their sample into bright($M_K \le -22.66$) and faint($M_K > -22.66$) luminosity classes as suggested by \citet{2007ApJ...661L..37B, 2009MNRAS.394.1991B}. Since their study focused on pseudobulges, the above-mentioned luminosity division was not reported by \citet{2013ApJ...767L..33V} for classical bulges. In our sample of classical bulges $\sim$81\% (83/102) are faint, and 19\% (19/102) are bright. When the sample is divided into featured and featureless classical bulges, $\sim$80\% (61/76) of the galaxies with featured bulges are faint and $\sim$20\% (15/76) are bright, whereas for galaxies with featureless bulges, $\sim$84\% (22/26) are faint, and $\sim$16\% (4/26) are bright (see  Figure \ref{fig:luminosity1}).

 We use the Wilson--Newcombe hybrid score method to test whether the faint and bright fractions differ between featured and featureless galaxy samples. The resulting  $1\sigma$ confidence interval for the difference includes zero in both cases(see Table \ref{tab:wilson_newcombe}). We find no statistically significant difference between the two populations at the adopted confidence level.  Although the majority of galaxies in both populations belong to the faint luminosity class, the similar faint and bright fractions indicate that the occurrence of central morphological features is not strongly associated with the overall K-band luminosity of the galaxy within the limitations of our sample.


This lack of a strong correlation between luminosity and the presence of central features suggests that the processes responsible for the development of these features operate similarly across different luminosity classes. This implies that internal mechanisms, such as secular evolution or minor mergers, may play significant roles in shaping the central regions of S0 galaxies, irrespective of their total luminosity.

Furthermore, our findings align with previous studies reporting a higher prevalence of pseudobulges in less luminous galaxies \citep{2008AJ....136..773F,2009MNRAS.393.1531G}. However, in the context of classical bulges, the luminosity dependence is not as pronounced, indicating that the formation processes of classical bulges may differ and are less influenced by the total luminosity of the galaxy.

The independence of central features from luminosity also suggests that factors such as galaxy interactions, merger history, and internal dynamics might be more critical in determining the central morphology of S0 galaxies than luminosity alone.

\begin{table}[ht]
\centering
\caption{Wilson $1\sigma$ confidence intervals and Newcombe
difference confidence intervals 
}
\label{tab:wilson_newcombe}
\renewcommand{\arraystretch}{1.6}
\setlength{\tabcolsep}{5.5pt}

\begin{tabular}{lcccccc}
\toprule

\multirow{2}{*}{\textbf{}} &
\multicolumn{2}{c}{\textbf{Featured ($n_1 = 76$)}} &
\multicolumn{2}{c}{\textbf{Featureless ($n_2 = 26$)}} &
\textbf{Newcombe} &
\textbf{Sig.} \\

\cmidrule(lr){2-3}
\cmidrule(lr){4-5}

 &
$x_1/n_1$ &
$1\sigma$ CI &
$x_2/n_2$ &
$1\sigma$ CI &
$\Delta$\,CI &
\\

\midrule


 Barred
  & $27/76$ (36\%) & $0.302,\ 0.412$
  & $7/26$ (27\%)  & $0.192,\ 0.364$
  & $-0.022,\ {+}0.182$
  & No \\

 Unbarred
  & $49/76$ (64\%) & $0.588,\ 0.697$
  & $19/26$ (73\%) & $0.636,\ 0.808$
  & $-0.182,\ {+}0.022$
  & No \\[4pt]


 Group/Clr
  & $58/76$ (76\%) & $0.711,\ 0.808$
  & $21/26$ (81\%) & $0.720,\ 0.873$
  & $-0.128,\ {+}0.054$
  & No \\

 Field
  & $18/76$ (24\%) & $0.192,\ 0.289$
  & $5/26$ (19\%)  & $0.127,\ 0.280$
  & $-0.054,\ {+}0.128$
  & No \\[4pt]


 Faint
  & $61/76$ (80\%) & $0.753,\ 0.844$
  & $22/26$ (84\%) & $0.763,\ 0.904$
  & $-0.120,\ {+}0.050$
  & No \\

 Bright
  & $15/76$ (20\%) & $0.156,\  0.247$
  & $4/26$ (16\%)  & $0.096,\ 0.237$
  & $-0.050,\ {+}0.120$
  & No \\

\bottomrule
\end{tabular}
\textit{Note.} The ``Sig., or Significant'' column indicates whether the Newcombe $\Delta$ CI confidence interval excludes zero at the $1\sigma$ level. ``No'' indicates that the interval includes zero, and thus the difference is not statistically significant.
\vspace{4pt}

\end{table}

\section{Analysis}
 An intriguing suggestion in the literature is that classical bulges can coexist with pseudobulges \citep{2005MNRAS.358.1477A,2010ApJ...716..942F}. This raises the exciting prospect of bulges being composed of two distinct components. Recent work by \citet{2015MNRAS.446.4039E} has demonstrated for a sample of S0 and spiral galaxies that pseudobulges and classical bulges are not mutually exclusive in galaxies; some galaxies possess both. In such cases, the outer component is the form of a flattened, kinematically cool pseudobulge within which an inner, rounder, kinematically hot spheroidal structure that represents the classical bulge is embedded. Our study, which focuses on classical bulges with high-resolution HST images of their central regions, provides a unique opportunity to investigate the opposite scenario: the presence of pseudobulges within 
classical bulges. In this section, we explore this interesting possibility through a 2-D decomposition of the central regions of our classical bulge sample.

\subsection{2-D decomposition of the central region of classical bulges}
\label{sec:decomposition}
We selected HST Wide Field Planetary Camera 2 (WFPC2) Planetary Camera (PC) images to extract structural parameters of the central regions of the sample galaxies.  These PC images have much higher resolution but do not display the complete galaxy. Using GALFIT software \citep{2002AJ....124..266P}, we decompose the galaxy light into bulge and disc components, modeling the bulge with a Sérsic function and the disc with an exponential function. For galaxies exhibiting a nuclear bar, we added a Sérsic component to account for its light contribution. Importantly, we did not provide an external sigma (error) image to GALFIT. Instead, GALFIT generate the sigma image internally from the input science image using the default noise model. During the fitting procedure, sky fitting was turned off, and the sky background was not treated as a free parameter.  GALFIT models galaxy surface brightness distributions using parametric functions, enabling quantitative characterisation of galaxy structural properties.
Our modeling focuses on the inner regions of galaxies (approximately the inner 1-2 kpc) to identify distinct components and subcomponents.

Some studies combine this approach with low-resolution, whole-galaxy images in the same band to better constrain the outer disc parameters. However, we do not adopt this approach, as our HST images span multiple bandpasses and we lack wide-field images in the same band for our sample galaxies. Instead, we concentrate on deriving structural parameters of the inner components via the available band images, following the methodology of \citet{2005AJ....129.2138L}.

 A reliable estimate of the point spread function (PSF) is essential for accurately modelling a galaxy’s surface-brightness profile. Since suitable stars are rarely available in the PC-chip images, we generated model PSFs using the Tiny Tim software \citep{2011SPIE.8127E..0JK}
 

We used SExtractor \citep{1996A&AS..117..393B} to generate mask files for unwanted or bad pixels that are present in the galaxy image frames. GALFIT provides a model image of the galaxy along with the structural parameters of the bulge and disc.
 We used the IRAF ellipse task in the STSDAS package \citep{1987MNRAS.226..747J} and compared the surface brightness profiles of the model galaxy image obtained from GALFIT and the HST image of the galaxy via the ellipse fitting technique described in \citet{2014ApJ...787..102C}.  The comparison of brightness profiles, along with the reduced $\chi^2$ values near unity and smooth residuals, helped us determine the quality of the fits.
 
For visual inspection, we selected the best available HST images, which span multiple bandpasses (Section \ref{sec:parent_sample}). 
To ensure reliable two-dimensional decomposition, we applied the GALFIT-based quality criteria outlined above and performed GALFIT modeling on the WFPC2 PC images. This conservative selection inevitably reduced the effective sample size. Some images were also excluded because of poor quality (e.g., low signal-to-noise ratio, artifacts, or PSF issues) that hindered modeling. Following these criteria, we obtained good fits for 69 out of 102 galaxies, as shown in Table \ref{2d_result_app}1. These two-dimensional decomposed galaxy images were in F450W, F555W, F702W, F606W, and F814W filters. To standardize the magnitudes across different filters, we transformed them to the F814W (I) filter via the transformation equations from \citet{2007ApJ...664..226L} and references therein. The transformation equations used are as follows: F555W - F814W = 1.4, F606W - F814W = 1.4, F702W - F555W = 0.61, and F450W - F555W = 0.92. 

Among these 69 galaxies, 54 are featured bulges, and 15 are featureless. 
We used a sample of 69  galaxies to plot a Kormendy diagram (described in Section \ref{sec:result} of this paper) using the structural parameters obtained from the bulge-disc decomposition of the central region.

To establish a reference Kormendy relation (KR) for the central region of elliptical galaxies, we selected 57 elliptical galaxies from  \citet{2005AJ....129.2138L}, 
which also utilized  HST WFPC2 observations, 
All 57 elliptical galaxies
did not have an observation in the same filter. The Observed elliptical images were available in F450w, F555W, F606W, F702W, and F814W filters. We performed a single Sérsic fit
to galaxy images via GALFIT to obtain values of mean surface brightness within the effective radius $\left<\rm{\mu_b} (<r_{\rm{e}})\right>$ and values of the effective radius $r_{\rm{e}}$ for galaxies. We maintained the same fitting procedures and criteria for goodness of fit as described above, except that we used a single Sérsic function for the elliptical galaxies, which are well-represented by this model because of the absence of a disc component.

We obtained good fits for 37 elliptical galaxies 
within a redshift of 0.02(see Table \ref{2d_result_app}2) . To construct the Kormendy relation, we transformed the magnitudes from the different filters to the F814W (I) filter via the same transformation equations mentioned earlier.  
The structural parameters derived from the GALFIT models were used to construct the Kormendy relation for elliptical galaxies. We then plotted our sample of classical bulges on the same diagram to examine their positions relative to this relation. This comparison helps assess whether the classical bulges follow the same Kormendy relation as elliptical galaxies, as expected, and provides a basis for identifying potential pseudobulge candidates.



\section{Results} \label{sec:result}
\subsection{Identification of Bulges: Case for the photometric composite-bulge candidates} 
We follow the criterion to classify the inner region into a classical bulge or pseudobulge by \citet{2013ApJ...767L..33V} as mentioned in Section \ref{sec:review_bulge}. Using the structural parameters obtained for 37 elliptical galaxies presented in Section \ref{sec:decomposition}, we arrived at the following Kormendy relation (KR) : 

\[< \mu_{b}(<r_{e}>)> =  ( 2.769\pm 0.256) log r_{e} + 17.576 \pm 0.092\] 

\begin{figure}[htb]
 \centering
	
\includegraphics[width=10cm]{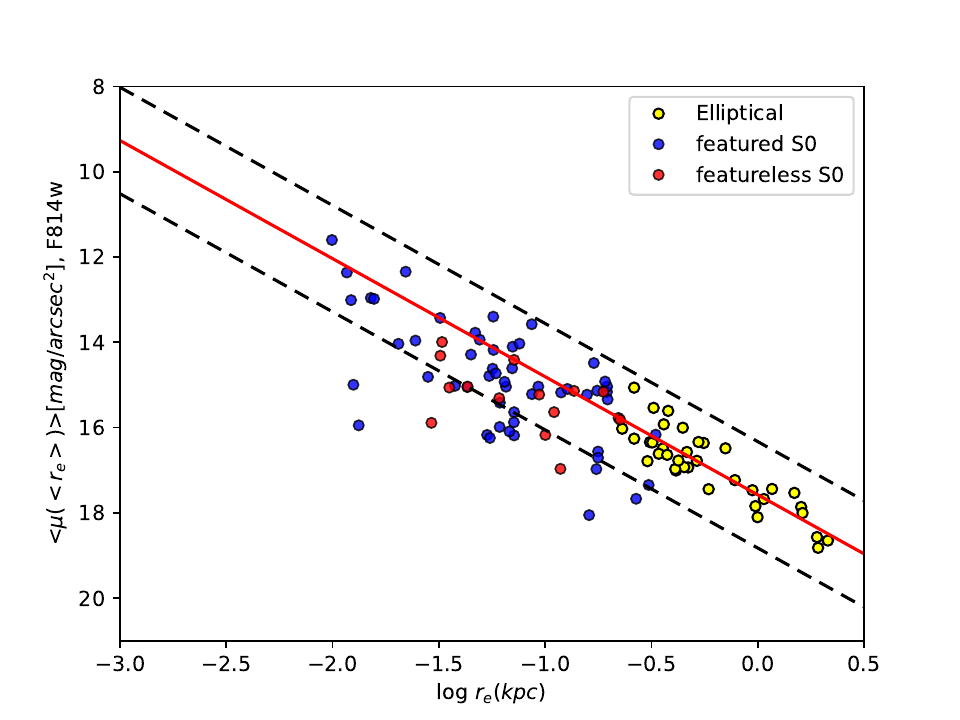}
\caption{The plot shows the Kormendy Relation(KR) for a featured (filled blue circle) and a featureless galaxy (filled red circle). The solid red line is the best-fit line to a sample of elliptical galaxies (filled yellow circle),  while the dashed lines mark the $\pm$ 3$\sigma$ limits.} 

\label{fig:Kormendy diagramm}

\end{figure}

The RMS scatter $\sigma$ in $< \mu_{b}(<r_{e}>)>$ is  0.416. The best-fit Kormendy relation (KR) for elliptical galaxies is shown by the red solid line in Figure \ref{fig:Kormendy diagramm}. In the same plot, elliptical galaxies are represented by filled yellow circles, featured galaxies by blue circles, and featureless galaxies by red circles. The dashed lines indicate the ($\pm$ 3$\sigma$) scatter around the best-fit KR for elliptical galaxies. \\

We identify 18 bulges that lie below the 3$\sigma$ line in the KR diagram and have Sérsic indices $n<2$ (see Figure \ref{fig:Kormendy diagramm} ). These 18 candidates constitute approximately 26\% of the 69 galaxies with reliable decompositions.

According to the classification criteria outlined in Section \ref{sec:review_bulge}, these structural parameters alone can be classified as pseudobulges. The difference between the global and central classifications reflects the spatial scales probed. The Spitzer 3.6 micron decompositions of \citet{2013ApJ...767L..33V} characterise the bulge over the whole galaxy. Our HST/WFPC2 decompositions are confined to the inner ~1-2 kpc. A globally classical bulge may therefore host a compact, disc-like central component whose light is negligible in a global fit, and which becomes separable only at HST resolution and on these small scales. The two classifications are thus complementary descriptions of bulge structure on different scales. The remaining galaxies (i.e, those within $3\sigma$ are classified as pure classical bulges.

We note that our identification relies on a single  Sérsic + disc model applied to the central region. A formal comparison between single and two-component bulge models would require constraining the outer bulge and disc with wide-field imaging in the same band, which is not available for our sample. The choice of decomposition methodology for composite bulges remains debated in the literature, and such multi-component modeling, together with kinematic confirmation, is deferred to future work on these candidates.


For comparison, \citet{2015MNRAS.446.4039E}  identified composite bulges by performing 2D bulge-disc decomposition and using HST images to separate discy pseudobulges from rounder classical bulges. To confirm the classification, they used $V_{dp}/\sigma$ from spectroscopy ($> 1$ for pseudobulges,$ < 1$ for classical bulges) and Schwarzschild modeling to verify the distinct kinematics of each component. In contrast, our identification is based exclusively on photometric information derived from HST/WFPC2 images and the Kormendy relation. Therefore, our classification should be interpreted as evidence for photometric composite-bulge candidates rather than a direct kinematic confirmation of distinct bulge components.


Following the  pseudo bulge  criteria of \citep{2004ARA&A..42..603K} and \citep{2013ApJ...767L..33V},  we investigate the central region($10^{\prime\prime}$) of HST images
 for 18 photometric composite-bulge candidates bulges. Among these, 14 bulges are featured \footnote{
NGC 5587, NGC 0193, NGC 3607, NGC 0936, NGC  4435, NGC 4694, NGC 4526, NGC 3593, NGC 4150, NGC 0383, NGC 4143, NGC 4371, NGC 4477, NGC 2787}, and four bulges \footnote{NGC 2300, NGC 4659, NGC 1023, UGC 04551} are featureless. However, the GALFIT residual maps of the four featureless photometric composite-bulge candidates reveal structures in their central regions. The residual map of NGC 2300  shows an X-shaped structure, whereas the residual maps of  NGC 4659, 1023, and UGC 04551 
 show a significant bright residual in their central region. 
Furthermore, seven out of  18 photometric composite-bulge candidates \footnote{NGC 0936, NGC 4435, NGC 4526, NGC 4143, NGC 4371, NGC 4477, NGC 2787} host global bars(i.e., they are barred galaxies). Among these, four galaxies, NGC 4435, NGC 4526, NGC 4371, and NGC  2787, exhibit dusty ring structures, whereas NGC 4477 has a dusty spiral structure. The central regions of  NGC 0936 and NGC 4143 display dust lanes/patches. These nuclear features are commonly associated with secular evolution and bar-driven gas inflow in disk galaxies.
Interestingly,  NGC 4371 has been extensively studied as a composite bulge with a nuclear ring \citep{2008IAUS..245..113E,2015A&A...584A..90G}. Although these visual morphological features are based on high-resolution HST images, detailed spectroscopic studies are needed to further constrain the kinematics and dynamics of these nuclear structures.

\begin{figure*}[!htb]
\centering
\includegraphics[width=13.5cm]{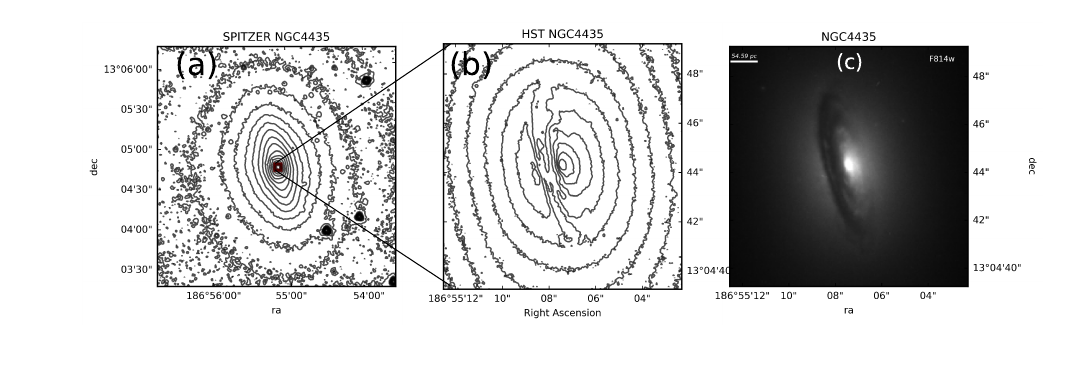}
\includegraphics[width= 13.5cm]{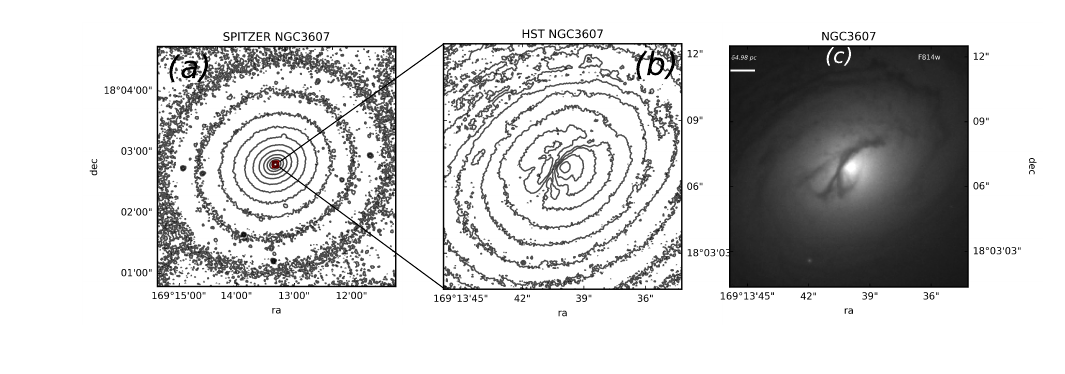}
\caption{Imaging overview of galaxies harboring the photometric composite-bulge candidates: NGC 4435 (top) hosts a global bar characterized by a nuclear ring. NGC 3607 (bottom) is globally unbarred and characterized by a nuclear dust lane. The Spitzer image isophote contour is on the left, the WFPC2/PC isophote contour is in the middle, and the right side is a grayscale image of the galaxy.}

 \label{fig:ex_feature}
\end{figure*}
\begin{figure*}[!htb]
\centering
\includegraphics[width= 13.5cm]{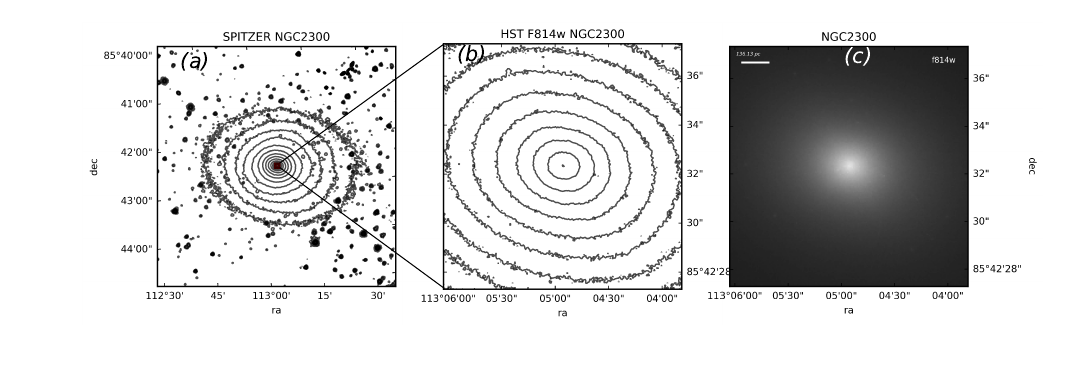}
\caption{Imaging overview of a galaxy harboring a photometric composite-bulge candidates, NGC 2300, characterized by a featureless central region.}

 \label{fig:ex_smooth}
\end{figure*}

Based on the K-band absolute-magnitude cutoff, 16 photometric composite-bulge candidates fall into the faint luminosity class, whereas only two galaxies, NGC 0193 and NGC 0383, fall into the bright luminosity class. Interestingly, NGC 0193, NGC 5587, and NGC 2787 are field galaxies and are classified as having features; notably, NGC 2787 is a barred galaxy. Figures \ref{fig:ex_feature} and \ref{fig:ex_smooth} show examples of photometric composite-bulge candidates with and without features, respectively.

\subsubsection{Nuclear structures in Pure Classical Bulges}
We find 51  bulges within the $ 3\sigma$ lines in the  Kormendy diagram ( Fig. \ref{fig:Kormendy diagramm}). These galaxies are also classified as classical bulges using their Spitzer images, which cover large or entire galaxies in almost all cases. We refer to these galaxies as {\it pure classical bulges}. In HST images, many of these galaxies show features in the central region. For example, NGC 2950, NGC 4111, and NGC 6684 have nuclear bars,  NGC 524 and NGC 3115 display nuclear rings, and NGC 4570 shows nuclear discs. NGC 0838, NGC 1482, NGC 3081, and NGC 4596 show nuclear spiral features in the nuclear region. NGC 4342, NGC 3414, and NGC 5532 display peculiar structures in their central region.

In pure classical bulges, a global bar is present in $\sim$33\% (17/51) of the galaxies, while $\sim$ 67\% (34/51) do not have global bars. Interestingly, out of 17 galaxies having global bar, 11 are found to have a nuclear bar \footnote{NGC 4612, NGC 3945, NGC 1326, NGC 2950, NGC 7465, NGC 2681, NGC 6684, NGC 7280, NGC 3489, NGC 1358, NGC 3081} and six galaxies \footnote{NGC 4203, NGC 7743, NGC 1316, NGC 5689, NGC 4385, NGC 1386} central regions are mostly characterized with dust lane. 

In the sample, of the 11 galaxies with nuclear bars, five have nuclear bars that are visually apparent in the HST images \footnote{NGC 2950, NGC 7465, NGC 6684, NGC 7280, NGC 1358}. In contrast,  six galaxies \footnote{NGC 4612, NGC 3945, NGC 1326, NGC 2681, NGC 3489, NGC 3081}, exhibit nuclear bars revealed through the residual images from GALFIT fitting. It is noted that NGC 4612 is the only galaxy classified as a featureless bulge with a global bar and a nuclear bar. In these galaxies, we performed fitting of 'bulge + disc + bar' in the subsequent GALFIT fitting to obtain the structural parameters for bars. Note that most of the nuclear bars have already been reported in the literature except for NGC 1358.


 \section{Discussion and Conclusion}
A general perspective suggests that both classical bulges and elliptical galaxies originate primarily from galaxy mergers. While major mergers involving disc galaxies typically lead to the formation of elliptical galaxies, minor mergers with mass ratios ranging from 4:1 to 10:1 can result in disc galaxies featuring bulges \citep{2005A&A...437...69B}. However, understanding whether major or minor mergers are responsible for generating classical bulges in S0 galaxies remains a challenge. Through the analysis of high-resolution HST images, our research on the central regions of S0 galaxies aims to elucidate this mystery by distinguishing between {\it featured} and {\it featureless} bulges, providing valuable insights into the preferred type of merger.

In the case of {\it featured} classical bulges, the most prevalent characteristic is the presence of dust in the central region. These conspicuous dust features are believed to result from the collision of gas-rich discs \citep{2015MNRAS.451.3269V}, with the distribution of dust extending from the galaxy's outskirts to its center \citep{2021A&A...650A..34R}. Both minor and major mergers involving gas-rich disc galaxies can produce these features. However, dust features originating from major mergers are typically located in the central region of the resulting galaxy, as they are observed a considerable time after the merger event \citep{2001AJ....121.2928T, 2005AJ....129.2138L, 2020MNRAS.498.2766W}. In contrast, a minor merger can give rise to features such as a nuclear ring/spiral and stellar knots, as demonstrated by \citet{2011A&A...533A.104E} via N-body simulations of minor mergers.

A considerable proportion, estimated to be approximately 10\% to 20\%, of the present-day S0 galaxies may have developed their bulges in the early stages through rapid collapse and subsequent swift star formation, resembling the formation process observed in elliptical galaxies \citep{2005A&A...434..109A}. Alternatively, they could have originated from the gradual removal of gas from spiral galaxies, causing changes in morphology, as suggested by \citet{Abadi1999}. This latter mechanism is more likely to occur in S0 galaxies located in dense environments, where classical bulges are probably formed through the gas-stripping process from the spiral galaxy's disc. The classical bulges formed in this manner lack distinctive features. 

In our sample, most of these {\it featured} classical bulges are found in cluster and group environments, emphasizing the significant role of morphological evolution processes in determining galaxy types and the formation of {\it featured} classical bulges in S0 galaxies. This distribution motivates us to examine whether dense environments are associated with differences in the occurrence of central morphological features. However, when the relative fractions of featured and featureless classical bulges are compared quantitatively, we find no statistically significant evidence for a difference between galaxies in group/cluster and field environments. Similar results are obtained when the sample is divided according to global bar presence and total K-band luminosity. As summarized in Table \ref{tab:wilson_newcombe}, quantitative statistical comparisons show that the differences in the fractions of featured and featureless classical bulges across environment, global bar presence, and K-band luminosity are not statistically significant. In all comparisons, the Newcombe confidence interval $\Delta$Cl for the difference in fractions includes zero at the adopted confidence level.

These results suggest that, within the statistical limitations of our sample, the occurrence of featured and featureless classical bulges is not strongly associated with large-scale environment, global bar presence, or the total K-band luminosity of the host galaxy. Although both bulge types are found in group and cluster environments, their relative frequencies are statistically similar to those observed in field galaxies.

Our results are consistent with the interpretation that local processes, rather than the global environment alone, may contribute to the diversity of central morphological structures in S0 galaxies. Such processes may include minor mergers, the availability and redistribution of cold gas, local gravitational perturbations, and secular evolution. However, the present photometric analysis cannot distinguish the relative contributions of these mechanisms, and complementary kinematic observations are required to establish their respective roles.


Our investigation suggests that classical bulges may have complex origins, and the assumption that galaxies exclusively possess either a pseudobulge or a classical bulge likely oversimplifies the situation. It has been observed that mixed types of classical and pseudobulges can coexist within the same galaxy \citep{2005MNRAS.358.1477A, 2009MNRAS.393.1531G, Nowak2010}, known as composite bulges. However, there are limited studies on these composite bulges, and their frequency remains insufficiently determined. Employing  HST imaging for photometric analysis in the central region can provide more insights into these bulges.

In the present study of the central regions of S0 galaxies, we identified 18 photometric composite-bulge candidates, in which a pseudobulge-like central component is embedded within a globally classified classical bulge. This configuration is consistent with the composite bulge scenario proposed by \citet{2012MNRAS.420.1092D} for the bulge of the double-barred galaxy NGC 0357. Our interpretation differs from that of \citep{2015MNRAS.446.4039E}, who identified a composite bulge using a combination of photometric decomposition and stellar kinematics to distinguish classical and pseudobulge components. In contrast, our identification is based solely on photometric evidence from the high-resolution HST/WFPC2 images.

Interestingly, 7 of the 18 photometric composite-bulge candidates are hosted by galaxies with global bars, and several of these galaxies exhibit nuclear rings or nuclear spiral structures in their central regions. Although this does not establish a causal connection, the coexistence of global bars and nuclear substructures is consistent with the scenario in which bar-driven secular evolution contributes to the buildup of central stellar structures in some S0 galaxies. The remaining photometric composite-bulge candidates include both morphologically featured systems (i.e., dust lanes, nuclear rings, and nuclear spiral structures) and featureless systems, indicating that these bulges are not restricted to a single nuclear morphology. Overall, our result is consistent with the view that these bulges may arise through multiple evolutionary pathways involving both secular evolution and merger-related processes. However, the relative contribution of these mechanisms cannot be determined from photometric data alone.


Recent studies have further emphasized the importance of secular processes in shaping galaxy bulges. For example,  \citet{2016ASSL..418..431K} highlighted that internal processes, such as bar-driven secular evolution, can significantly contribute to the buildup of pseudobulges in disc galaxies. Additionally,  \citet{2016ASSL..418...41F} suggested that star formation in pseudobulges can occur over extended periods, contrasting with the rapid formation timescales associated with classical bulges formed via mergers.

Our findings also have implications for understanding the evolutionary pathways of S0 galaxies. The identification of photometric candidates for composite bulges suggests that some S0 galaxies, globally classified as hosting classical bulges, may also contain a pseudobulge-like component. This possibility is consistent with a scenario in which an initially formed classical bulge, potentially through violent processes such as mergers, is followed by the gradual development of a pseudobulge-like component through secular evolution. Although our photometric analysis does not establish this formation sequence, such a scenario is consistent with the hierarchical framework of galaxy formation and highlights the potentially complex evolutionary histories of S0 galaxies.


To summarize the present study, we explore the central regions of S0 galaxies that harbor classical bulges by utilising high-resolution HST images. Through meticulous case-by-case visual inspection, we observed diverse features in the central regions of nearly 75\% of classical bulges in S0 galaxies. This suggests that these structures may arise from a combination of merger-related processes, secular evolution, and other mechanisms. Employing accurate two-dimensional photometric decomposition of the galaxy images, we extracted the structural properties of the central bulges, revealing a more complex bulge candidates type in our sample: namely, photometric composite-bulge candidates embedded within classical bulges. The existence of these photometric composite-bulge candidates bulges in S0 galaxies has been insufficiently investigated, and understanding their kinematic properties is crucial for understanding how the presence of distinct bulge types, each with different formation histories and timescales, can influence current models of bulge formation.

Our study underscores the complexity of bulge formation in S0 galaxies and emphasizes the importance of high-resolution imaging in revealing subtle features that provide clues to their evolutionary histories. Future work involving integral field spectroscopy and detailed kinematic modeling will be essential to unravel the formation processes of these photometric composite-bulge candidates and to refine our understanding of S0 galaxy evolution. Moreover, expanding the sample size and incorporating multiwavelength observations could provide a more comprehensive picture of the interplay between merger-driven and secular processes in shaping S0 galaxies.

\section{Acknowledgment}
We thank the anonymous reviewers for their insightful comments, which have improved the content and presentation of this  manuscript. 
We sincerely thank Kaustubh Waghmare for providing and allowing us to use his data. We deeply thank Sudhanshu Barway for his invaluable contributions, insightful discussions, and expert advice. This research is based on observations made with the NASA/ESA Hubble Space Telescope obtained from the Space Telescope Science Institute, which is operated by the Association of Universities for Research in Astronomy, Inc., under NASA contract NAS 5-26555. This work is based [in part] on observations made with the Spitzer Space Telescope, which was operated by the Jet Propulsion Laboratory, California Institute of Technology, under a contract with NASA. This research  uses of the NASA/IPAC Extragalactic Database (NED), which is operated by the Jet Propulsion Laboratory,  California Institute of Technology (Caltech) under contract with NASA.










\bibstyle{sn-basic}
\bibliography{reference.bib}

 \begin{appendices} \label{sec:appendix}
 
 \section{Table: 2-d Decomposition result}\label{2d_result_app}
\addtolength{\tabcolsep}{7pt} 
\scriptsize
\renewcommand{\arraystretch}{0.7}
\title{\textbf{Parameters:-} 2-d decomposition of 69 S0s galaxies.}


\begin{longtable}{l|lll|ll}

\multicolumn{1}{l|}{\textbf{Galaxy}}  & \multicolumn{1}{c}{\textbf{Bulge}} & \multicolumn{1}{l}{}  & \multicolumn{1}{l|}{} & \multicolumn{1}{c}{\textbf{Disc}} & \multicolumn{1}{l}{}  \\  
\multicolumn{1}{l}{} & \multicolumn{1}{l}{$r_{e}$} & \multicolumn{1}{l}{$< \mu_{b}>$} & \multicolumn{1}{l}{n}  & \multicolumn{1}{c}{$r_{d}$} & \multicolumn{1}{l}{$ \mu_{0_d}$}  \\
\endfirsthead

\multicolumn{6}{c}%
{{\bfseries \tablename\ \thetable{} -- continued }} \\
\hline
\endhead

\hline \multicolumn{6}{r}{{ Continued.... }} \\ 
\endfoot

\endlastfoot
\hline

 ESO 507-045&0.57   &   15.16  &  1.14  	&  2.08 &  15.15 \\ 
  IC 5267   & 0.73  &   15.21  &  0.89 	&  2.6  &  14.52 \\
  NGC 0193  & 0.54  &   18.05  &  0.18 	&  1.85 &  15.25 \\
  NGC 0383  & 0.5   &   16.97  &  0.14 	&  2.16 &  15.2  \\
  NGC 0474  & 0.69  &   15.64  &  0.65 	&  1.97 &  14.92 \\
  NGC 0507  & 0.67  &   15.82  &  0.6  	&  1.99 &  14.97 \\
  NGC 0524  & 0.39  &   14.93  &  0.81 	&  2.35 &  14.54 \\
  NGC 0541  & 0.84  &   17.35  &  0.24 	&  1.8  &  15.46 \\
  NGC 0545  & 0.61  &   15.77  &  0.75 	&  1.73 &  15.25 \\
  NGC 0936  & 0.69  &   16.09  &  0.78 	&  2.47 &  14.26 \\
  NGC 1023  & 0.8   &   15.06  &  0.88 	&  2.57 &  14.58 \\
  NGC 1316  & 0.7   &   13.58  &  0.82 	&  2.66 &  13.55 \\
  NGC 1326  & 0.16  &   12.96  &  1.26 	&  2.14 &  14.06 \\
  NGC 1358  & 0.72  &   15.34  &  1.65 	&  1.42 &  14.63 \\
  NGC 1386  & 0.91  &   14.79  &  0.76 	&  2.56 &  15.24 \\
  NGC 1411  & 0.69  &   13.78  &  1.57 	&  2.36 &  14.15 \\
  NGC 1553  & 2.12  &   15.23  &  1.21 	&  .... &  ....  \\
  NGC 2300  & 0.9   &   16.97  &  0.71 	&  2.47 &  15.58 \\
  NGC 2329  & 0.06  &   12.34  &  4.58 	&  1.65 &  15.25 \\
  NGC 2549  & 0.84  &   15.31  &  1.01 	&  2.39 &  13.82 \\
  NGC 2681  & 0.21  &   11.61  &  1.04 	&  2.02 &  13.81 \\
  NGC 2787  & 0.58  &   14.81  &  0.6  	&  2.78 &  14.58 \\
  NGC 2950  & 0.35  &   13.43  &  1.25 	&  0.91 &  13.16 \\
  NGC 3065  & 0.68  &   15.23  &  1.12 	&  2.14 &  14.53 \\
  NGC 3081  & 0.1   &   12.98  &  1.51 	&  0.73 &  14.16 \\
  NGC 3115  & 2.02  &   15.04  &  2.2  	&  3.5  &  14.64 \\
  NGC 3245  & 1.93  &   15.13  &  1.19 	&  2.75 &  13.58 \\
  NGC 3414  & 0.56  &   14.18  &  1.62 	&  2.3  &  14.74 \\
  NGC 3489  & 0.25  &   12.36  &  2.67 	&  2.42 &  13.98 \\
  NGC 3593  & 0.31  &   15.95  &  0.86 	&  2.88 &  15.24 \\
  NGC 3607  & 1.12  &   16.18  &  1.45 	&  2.64 &  14.17 \\
  NGC 3801  & 0.31  &   15.64  &  1.03 	&  2.15 &  15.85 \\
  NGC 3900  & 0.47  &   14.73  &  2.39 	&  2.41 &  15.94 \\
  NGC 3945  & 1.45  &   15.09  &  1.8  	&  .... &  ....	\\  
  NGC 4026  & 0.96  &   15.04  &  2.88 	&  2.54 &  15.07 \\
  NGC 4111  & 1.4   &   14.03  &  0.59 	&  2.89 &  12.58 \\
  NGC 4143  & 1.1   &   15.88  &  1.85 	&  2.29 &  13.93 \\
  NGC 4150  & 0.9   &   15.0   &  1.0  	&  2.1  &  15.1  \\
  NGC 4203  & 0.76  &   14.62  &  1.4  	&  2.27 &  14.25 \\
  NGC 4270  & 0.74  &   15.18  &  1.13 	&  2.62 &  15.22 \\
  NGC 4342  & 0.84  &   14.29  &  1.95 	&  2.03 &  14.69 \\
  NGC 4371  & 0.67  &   15.05  &  0.97 	&  3.0  &  14.63 \\
  NGC 4382  & 0.86  &   15.04  &  0.56 	&  2.59 &  14.02 \\
  NGC 4385  & 0.48  &   14.1   &  1.77 	&  2.1  &  15.81 \\
  NGC 4435  & 1.11  &   15.99  &  2.01 	&  2.5  &  14.29 \\
  NGC 4459  & 0.6   &   13.94  &  1.25 	&  2.62 &  14.63 \\
  NGC 4477  & 0.41  &   15.02  &  0.35 	&  2.52 &  14.05 \\
  NGC 4526  & 1.24  &   16.17  &  0.29 	&  2.98 &  14.52 \\
  NGC 4570  & 1.59  &   15.04  &  2.22 	&  3.03 &  14.78 \\
  NGC 4578  & 0.44  &   14.61  &  1.64 	&  2.13 &  14.51 \\
  NGC 4612  & 0.27  &   13.99  &  2.4  	&  2.14 &  14.66 \\
  NGC 4659  & 0.91  &   15.89  &  1.1  	&  2.16 &  15.05 \\
  NGC 4694  & 0.69  &   16.24  &  0.29 	&  2.81 &  15.21 \\
  NGC 5273  & 0.82  &   15.42  &  0.67 	&  2.25 &  15.4  \\
  NGC 5308  & 1.43  &   15.16  &  3.0  	&  3.45 &  15.4  \\
  NGC 5422  & 1.41  &   16.56  &  1.96 	&  2.65 &  16.56 \\
  NGC 5532  & 0.66  &   16.17  &  0.44 	&  1.95 &  13.56 \\
  NGC 5587  & 1.7   &   17.67  &  1.73 	&  3.88 &  18.32 \\
  NGC 5689  & 1.2   &   16.71  &  1.39 	&  2.58 &  16.14 \\
  NGC 5838  & 0.24  &   14.04  &  0.8  	&  2.32 &  15.06 \\
  NGC 5854  & 0.28  &   14.32  &  2.07 	&  2.44 &  16.19 \\
  NGC 6278  & 0.7   &   15.14  &  2.34 	&  .... &  .... \\
  NGC 6684  & 0.4   &   13.96  &  1.31 	&  2.63 &  14.72 \\
  NGC 6703  & 0.46  &   14.41  &  1.0  	&  2.2  &  14.75 \\
  NGC 7252  & 0.52  &   14.49  &  1.78 	&  2.32 &  15.68 \\
  NGC 7280  & 0.1   &   13.01  &  1.16 	&  2.12 &  15.92 \\
  NGC 7465  & 1.42  &   14.92  &  1.26 	&  .... &  ....  \\
  NGC 7743  & 0.49  &   13.4   &  2.17 	&  2.6  &  15.35 \\
  UGC 04551 & 0.84  &   16.17  &  1.25 	&  1.92 &  13.93 \\

  \hline
  
\caption{ Column 1 - The common name of a galaxy, \textbf{Bulge Parameters} Column 2 - bulge effective radius ``$r_{e}$" in arcsecond, Column 3 - ``$< \mu_{b}>$" is the average surface brightness of the bulge within its effective radius  in unit of mag per $arcsec^2$, Column 4 - Sérsic index ``n", \textbf{Disc Parameters} Column 5 - ``$r_{d}$" disc scale length in arcsecond , Column 6 - ``$ \mu_{0_d}$" is disc central brightness  in mag per $arcsec^2$  }
\label{galfit result 2D}

\end{longtable}

\title{\textbf{Parameters:-} 2-d decomposition of 37 Elliptical galaxies. }

\begin{longtable}{l|lll}

\multicolumn{1}{l|}{\textbf{Galaxy}} & \multicolumn{1}{l}{$r_{e}$} & \multicolumn{1}{l}{$< \mu_{b}>$} & \multicolumn{1}{l}{n}    \\
\endfirsthead

\multicolumn{4}{c}%
{{\bfseries \tablename\ \thetable{} -- continued }} \\
\hline
\endhead

\hline \multicolumn{4}{r}{{ Continued.... }} \\ 
\endfoot

\endlastfoot
\hline
NGC 584 	&	4.18 &	 16.78 &  0.9	  \\		
NGC 596	&	3.65 &   16.93 &  1.24    \\
NGC 821	&	3.55 &   16.92 &  1.65    \\
NGC 1427	&	3.17 &   16.79 &  1.92    \\
NGC 1439 &	3.59 &   17.01 &  0.94    \\
NGC 2434 &	3.74 &   16.49 &  0.92    \\
NGC 2974 &	4.3  &   16.36 &  0.78    \\
NGC 3379	&	4.17 &   15.06 &  1.18    \\
NGC 3585	&	4.7  &   16.57 &  0.95    \\
NGC 3610 &	3.08 &   15.92 &  1.77    \\
NGC 4125 &	4.83 &   16.93 &  0.83    \\
NGC 4291	&  	3.39 &   16.97 &  1.01    \\
NGC 4365	&	4.0  &   16.61 &  1.03    \\
NGC 4472	& 	4.78 &   15.54 &  0.79    \\
NGC 4494	&	3.37 &   16.34 &  1.64    \\
NGC 4589	&	4.32 &   17.44 &  0.82    \\
NGC 4649	&	4.95 &   15.61 &  0.73    \\
NGC 4660	&	3.51 &   16.26 &  2.71    \\
NGC 4709 &	4.68 &   17.53 &  0.53    \\
NGC 5018	&	3.66 &   16.49 &  1.9     \\
NGC 5576	&	3.62 &   16.64 &  1.07    \\
NGC 5813	&	3.15 &   16.77 &  1.29    \\
NGC 5845	&	2.27 &   16.03 &  1.94    \\
NGC 5982	&	3.78 &   17.23 &  0.82    \\
NGC 6876	&	5.86 &   17.86 &  0.36    \\
NGC 7626 &	4.29 &   18.1  &  0.56    \\
IC 1459	&	3.58 &   16.0  &  1.42    \\
NGC 5061	&	3.68 &   16.34 &  1.01    \\
NGC 1016 &	4.76 &   18.65 &  0.47    \\
NGC 1374 &	3.58 &   16.35 &  1.01    \\
NGC 4073 &	4.79 &   18.57 &  0.57    \\
NGC 5419	&	4.16 &   17.44 &  0.9     \\
NGC 5557 &	4.29 &   17.47 &  0.67    \\
NGC 7785 &	4.12 &   17.68 &  0.73    \\ 
IC 3370	& 	4.86 &   17.84 &  0.59    \\
ESO 462-15& 	4.19 &   18.0  &  0.7     \\
NGC 741	&	5.11 &   18.82 &  0.4     \\

\hline

\caption{Note: Table presents the galfitted result of Elliptical galaxies.  Column 1 - The name of a galaxy,  Column 2 -  effective radius  ``$r_{e}$" in arcsecond, Column 3 - ``$< \mu_{b}>$" is the average surface brightness of the elliptical galaxies within its effective radius  in unit of mag per $arcsec^2$. 
}
\label{galfit_elliptical}

\end{longtable}

 \end{appendices}


\end{document}